\documentclass[fleqn,usenatbib]{mnras}

\usepackage{newtxtext,newtxmath}

\usepackage[T1]{fontenc}

\DeclareRobustCommand{\VAN}[3]{#2}

\let\VANthebibliography\thebibliography
\def\thebibliography{\DeclareRobustCommand{\VAN}[3]{##3}\VANthebibliography}

\usepackage{graphicx}	
\usepackage{amsmath}	
\usepackage{ulem}

\newcommand{\fermi}{\textit{Fermi}}
\newcommand{\gama}{$\gamma$}

\title[Energetics for $\gamma$-ray flares in T Tauri stars]{\gama-ray detection from occasional flares in T Tauri stars of NGC\,2071 -- II. A model for the energetics}

\author[A. Fil\'ocomo et al.]{
A. Fil\'ocomo$^{1}$\thanks{E-mail: afilocomo@iafe.uba.ar},
G. J. Escobar$^{2,3}$,
L. J. Pellizza$^{1}$,
E. A. Pássaro$^{4}$,
L. Carvalho$^{1}$,
J. F. Albacete Colombo$^{5}$,
\newauthor{ L. A. Bignone$^{1}$},
S. Pedrosa$^{1}$
\\
$^{1}$Instituto de Astronomía y Física del Espacio, CONICET–UBA, Argentina\\
$^{2}$Instituto de Astrofísica de Canarias, E-38205 La Laguna, Tenerife, Spain\\
$^{3}$Universidad de La Laguna, Dpto. Astrofísica, E-38206 La Laguna, Tenerife, Spain\\
$^{4}$Facultad de Ciencias Astronómicas y Geofísicas, Universidad Nacional de La Plata, Paseo del Bosque s/n, B1900FWA La Plata, Argentina\\
$^{5}$Universidad Nacional de Río Negro, Sede Atlántica, Don Bosco y Leloir, Viedma CP 8500, Río Negro, Argentina
}

\date{Accepted XXX. Received YYY; in original form ZZZ}

\pubyear{\the\year{}}

\begin{document}
\label{firstpage}
\pagerange{\pageref{firstpage}--\pageref{lastpage}}
\maketitle

\begin{abstract}
Low-mass young stellar objects have recently been proposed as $\gamma$-ray emitters, since their flares could accelerate particles up to relativistic energies. A transient \textit{Fermi}-LAT source in the star-forming region NGC\,2071 has been interpreted as the first observational evidence of a $\gamma$-ray megaflare in a forming star. Here we explore whether the most recent flare model can account for this emission by testing their predictions against both the \gama{}-ray spectral energy distribution and flaring rate of the source, using a Bayesian procedure. The improved model reproduces both observables fairly well. Our results favour a flare arising in a star-disc connection over one in a loop anchored to the star at both ends. The data are incompatible with standard diffusive shock acceleration in a monatomic gas and could indicate that the relativistic particles or radiation contribute significantly to the pressure in the flaring region. Our model also suggests that the relativistic proton production efficiency is higher than in solar flares. These results provide quantitative constraints on the physical conditions and particle acceleration mechanism in the only candidate $\gamma$-ray flare from a low-mass young stellar object.
\end{abstract}



\section{Introduction}

The \textit{Fermi Gamma-ray Space Telescope} is at present the most sensitive telescope at low \gama-ray energies \citep{atwood2009}. Its Large Area Telescope (LAT) observes the Universe in the energy range from $20\, \mathrm{MeV}$ to $300\, \mathrm{GeV}$. Since its launch in 2008, \textit{Fermi-LAT} has continuously observed the sky, leading to the publication of four catalogs so far \citep[the last one with three data releases;][]{abdo2010, nolan2012, acero2015, abdollahi2020, ballet2020, abdollahi2022, ballet2023}. Due to the difficulty in determining the direction of incidence of radiation in this band, the uncertainty in the position of the detected sources is large \citep[the single-photon on-axis angular resolution is $\sim 0.15^\circ$ for $\mathrm{E} > 10\,\mathrm{GeV}$;][]{atwood2009}, leading to ambiguities when searching for counterparts at lower energies to identify the objects responsible for the emission. Indeed, between $26$ and $43\%$ of the sources in the published catalogues remain unidentified, which may hide new types of astrophysical systems or large fractions of the populations of known ones. Finding the counterparts of unidentified {\fermi} sources is therefore one of the current drivers of research in high-energy astrophysics.

Around 67\% of the unidentified sources in the most recent {\fermi} catalog \citep[4FGL-DR4,][]{ballet2023} are located near the Galactic plane (Galactic latitudes $|b| < 5^\circ$), which suggests that the systems responsible for the emission belong to the Milky Way. Many types of such systems are indeed known to emit \gama-rays: pulsars \citep[\textit{e.g.}][]{sturrock1971, smith2008}, colliding-wind binaries \citep[\textit{e.g.}][]{pshirkov2016, balbo2019}, and supernova remnants \citep[\textit{e.g.}][]{gaisser1998, divenere2018} comprise part of the zoo of identified {\fermi} sources. All of these are evolved objects, which renders a few significant associations of unidentified sources with star-forming regions (SFRs) scattered over the Galactic plane \citep[\textit{e.g.}][]{romero2010}. These associations indicate that young stellar populations are plausible contributors to the \gama-ray sky. Motivated by this finding, some works have proposed that low-mass young stellar objects (LMYSOs) could generate observable \gama-ray radiation \citep{delvalle2011, kimura2023}.

LMYSOs are stars with masses $\lesssim 3~\mathrm{M}_\odot$ going through their formation stages and typically located in dense SFRs where gas and dust are still abundant. They are classified into evolutionary classes 0, I, II, and III, based on how their spectral energy distributions (SEDs) reveal the amount and structure of the surrounding material. These objects often host strong, topologically complex magnetic fields that are thought to be generated by a dynamo in their deep convective zones \citep[\textit{e.g.}][]{tayler1987, verma2013, emeriau-viard2017}. Conditions in their magnetically active coronae are, at least in the more evolved stages, assumed to be similar to those in the Sun where magnetic loops grow and eventually reconnect, giving rise to flares that suddenly emit large amounts of electromagnetic radiation from radio to X-rays \citep{gudel2007}. Reconnection sites are also ideal for the acceleration of elementary particles to relativistic energies through Fermi-type mechanisms \citep{somov1997}, thus providing the conditions for the emission of \gama{}-rays.

Flares from LMYSOs have been the subject of numerous studies, primarily in soft X-rays \citep[\textit{e.g.}][]{feigelson1981, montmerle1983, feigelson1999, getman2005, getman2008a, getman2008b}, showing that they have evolutionary timescales and light curves similar to those of solar flares. However, flares in young stars tend to be, on average, more luminous and energetic because of stronger large-scale magnetic fields and hotter coronae. The energy released in X-rays during a solar flare is in the range $E_\mathrm{X} \sim 10^{29} - 10^{32}~\mathrm{erg}$, while flares in young-stars can reach $10^{38}~\mathrm{erg}$ \citep{Getman2021a}. The most powerful among the latter are classified as \textit{superflares} ($10^{34}~\mathrm{erg} < E_\mathrm{X} \leq 10^{36.2}~\mathrm{erg}$) and \textit{megaflares} ($10^{36.2}~\mathrm{erg} < E_\mathrm{X} < 10^{38}~\mathrm{erg}$), where the upper limit corresponds to the most energetic observed flare \citep{Getman2021a}. The large amount of energy released in the latter suggests that protons and electrons could be accelerated up to relativistic regimes and cooled down by emitting \gama-ray radiation. Furthermore, \gama-ray flare events have been observed on the Sun \citep[\textit{e.g.}][]{ackermann2014,lysenko2020}, therefore they would also be expected in LMYSOs, especially during megaflares.

Despite studies and observations of flares in LMYSOs, the geometry of the magnetic loops in these objects is still under debate. In the early stages of a protostar, it is still argued whether a well-established magnetosphere can exist; even the origin and topology of the magnetic field in these phases remain open questions \citep{ahmad2025}. In this context, flare models based on magnetic links between the star and the disc can be considered natural in very early stages (class 0/I), where the magnetic structure might be strongly influenced by accretion. The models proposed so far to explain the emission at high energies in protostars assume star-disc interaction scenarios, where the accumulation and release of magnetic energy provided by accretion generate flares capable of accelerating particles to relativistic energies \citep[and references therein]{delvalle2011, takasao2019, kimura2023}. However, even if a magnetosphere is not present from the beginning, it is expected that the stellar field will eventually prevail and close magnetic lines around the star as the accretion rate decreases and the internal structure stabilises. In evolved stages (class II/III), flares in closed loops anchored only to the star become a valid and physically plausible scenario. 

The topology of the loops hosting the most energetic flares nevertheless remains controversial. On one hand, megaflares are observed with similar characteristics in LMYSOs at all evolutionary stages, including discless class III objects, which has been interpreted as evidence that they arise in loops anchored to the stellar surface \citep{Getman2021a}. On the other hand, the modelling of flare light curves in the deepest X-ray observations of star-forming regions requires loops as long as 10–20 stellar radii that persist for one to two days \citep{favata2005, flaccomio2009b}. This has been further supported by the detection of plasma sloshing oscillations during the decay of two long-duration flares in the Orion Nebula Cluster \citep{reale2018}. Hot loops of this size, comparable to the corotation radius, can only remain in mechanical equilibrium with both footprints on the star if additional support, such as a stellar wind, is present \citep{aarnio2012}. A loop connecting the stellar polar region with the inner disc, in contrast, offers a more natural configuration \citep{reale2018}.  Since neither scenario can be ruled out on observational grounds, the magnetic topology of the loops hosting megaflares remains an open question. In this work we consider both configurations.

The first effort to model high-energy emission from flares of LMYSOs was made by \cite{delvalle2011}. In that work, the authors investigated particle acceleration and non-thermal radiation in class II LMYSOs magnetospheres using a phenomenological approach. Although this model demonstrated that \gama-ray emission from young stars is possible, they relied on parametrised prescriptions for particle injection and acceleration efficiencies, and did not explicitly link the non-thermal particle population to the dynamics of magnetic reconnection events. More recently, \cite{kimura2023} presented a model for high-energy emission associated with protostellar flares motivated by magnetohydrodynamic simulations of giant flares by \cite{takasao2019}. In their model, the magnetic energy released during a flare is directly linked to the acceleration of non-thermal particles and the resulting \gama-ray emission. The protostellar application considered by \cite{kimura2023} is motivated by a star–disc interaction scenario, but the equations that describe particle acceleration and \gama-ray emission depend only on the physical conditions within the flaring loop and are not intrinsically tied to a star–disc magnetic connection. Furthermore, the authors point out that flares in more evolved protostars may resemble solar ones.

The work by \cite{kimura2023} offers a consistent description of flare activity in the early stages of LMYSOs. The authors focus on estimating the detectability of such flares with the \textit{Cherenkov Telescope Array Observatory} (CTAO), specifically for solar-like flares and three configurations of protostellar star--disc flares. They find that hundreds of simultaneous energetic events are required to achieve detection at TeV energies, which seems unlikely as the most energetic flares last for a few hours and repeat with a period of years \citep{Getman2021a}. However, existing \gama-ray data from \fermi-LAT already provide significant constraints on emission from nearby SFRs \citep{filocomo2023}, which could be used to test the model of \cite{kimura2023} and shed some light onto the physics driving LMYSO flares.

In this work, we build upon the model of \cite{kimura2023} motivated by the \gama-ray megaflare reported in \cite{filocomo2023}. We extend their framework by identifying the region of parameter space in which the model assumptions are valid, computing the X-ray energy released by the modelled flares, and treating the particle injection index as a free parameter (Sec.~\ref{sec:model}). We show that the model of \citet{kimura2023} can describe energetic events resembling megaflares, and we determine the physical conditions under which they are produced by performing a fit to the data presented by \citet{filocomo2023}. We use a Bayesian Markov-Chain Monte Carlo (MCMC) analysis to extract the maximum information available in both the SED and light curve observed by these authors, and to obtain a robust estimate of the underlying uncertainties.

The paper is organised as follows. Sec.~\ref{sec:model} summarises the model of \cite{kimura2023}, describing where we adopt different assumptions. Sec.~\ref{sec:param_space} explores the physically-allowed region of its parameter space and the corresponding X-ray energetics, showing that it is capable of producing the whole range of observed flares. Sec.~\ref{sec:fitting} describes the procedure used to fit the model to available \fermi{} data, whereas Sec.~\ref{sec:results} shows the results of the fit. Finally, Sec.~\ref{sec:conclusions} describes the physical insight gained from our results and presents our conclusions.

\section{Model summary}
\label{sec:model}

As mentioned above, we build on the flare model proposed by \cite{kimura2023} exploring its parameter space beyond the sample cases presented by these authors, and using it to fit the observations that provide the only known evidence to date of a \gama-ray megaflare in a star in formation \citep{filocomo2023}.

\begin{figure*}
    \centering
    \includegraphics[width=1.0\linewidth]{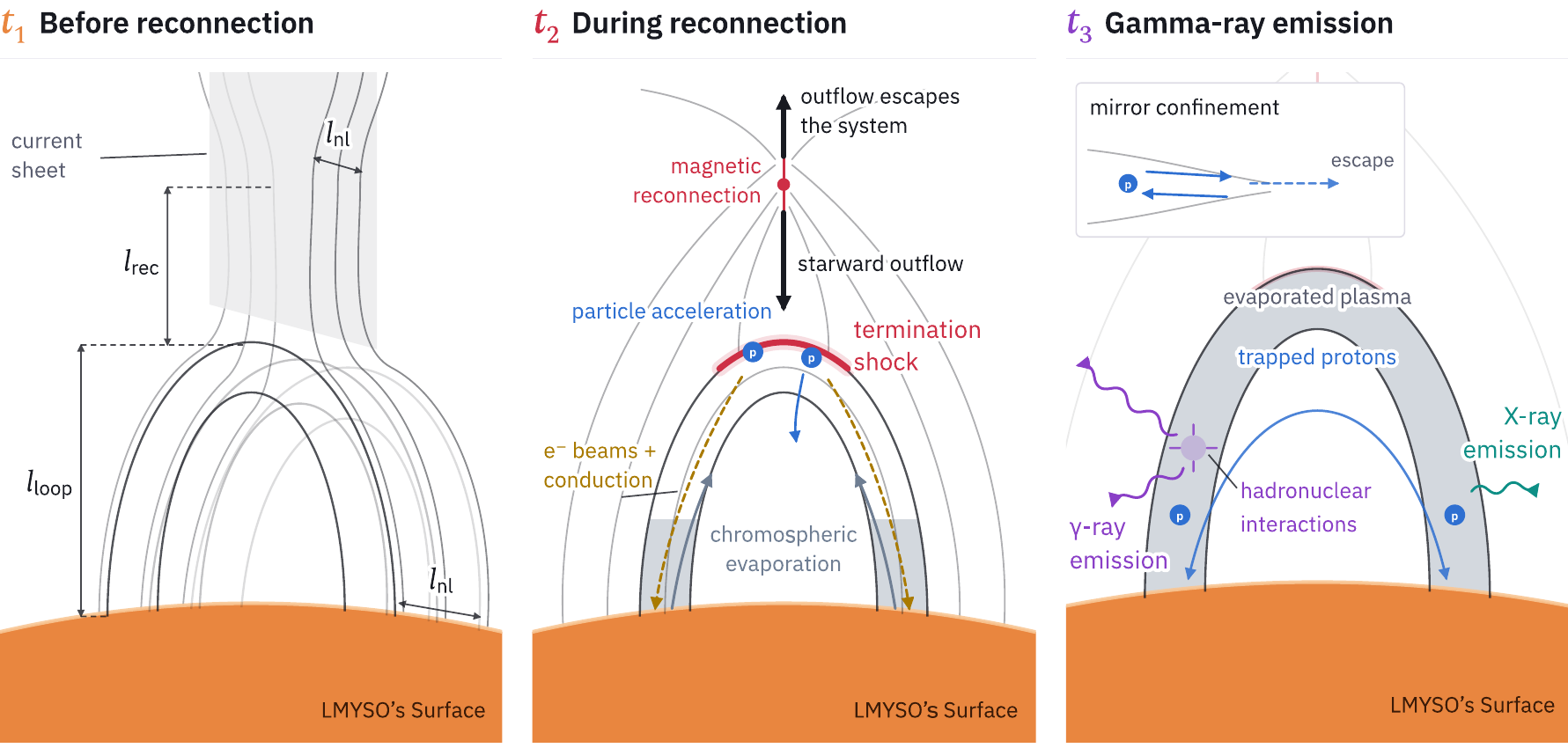}
    \caption{Schematic view of the flare model associated with a star-star magnetic loop, adapted from \protect\cite{kimura2023}, in three stages. \textit{Left}: before reconnection, a current sheet of length $l_\mathrm{nl}$ (neutral line) lies above a closed magnetic loop of semi-length $l_\mathrm{loop}$, with the reconnection point located at a height $l_\mathrm{rec}$ above the loop top. \textit{Centre}: magnetic reconnection drives bipolar outflows. The upward outflow escapes the system, while the starward outflow forms a termination shock at the loop top, where particles are accelerated through diffusive shock acceleration. The energy released is carried to the stellar surface by thermal conduction and non-thermal electron beams, driving chromospheric evaporation. \textit{Right}: the relativistic protons are advected into the loop, where they are trapped by magnetic mirroring, and interact with the evaporated plasma through hadronuclear collisions, producing $\gamma$-ray emission. The same plasma and the accelerated electrons also radiate in X-rays through thermal bremsstrahlung and synchrotron emission, respectively. For the scenario describing emission in a star-disc loop, see Fig.~3 of \protect\cite{kimura2023}.}
    \label{fig:flare_scheme}
\end{figure*}

The \gama-ray emission in this model is based on hadronic processes triggered by magnetic reconnection events in the corona of a star, above a closed magnetic loop (for flares associated with star-star magnetic loops). These events produce bipolar outflows, one of which propagates outward and escapes the system, while the other travels towards the stellar surface and forms a termination shock at the top of the loop. At this shock, particles undergo diffusive shock acceleration up to relativistic energies. At the same time, the energy released around the shock is transported to the star by thermal conduction and non-thermal electron beams, driving chromospheric evaporation. The relativistic protons are confined within the loop due to the magnetic mirror effect, allowing efficient hadronuclear interactions with the evaporated plasma. These interactions produce neutral pions, whose decay leads to \gama{}-ray emission. Fig.~\ref{fig:flare_scheme} shows the model sequence for a flare associated with a star-star disc magnetic loop. The remainder of this section summarises the physics of the model presented by \citet{kimura2023}, adopting their notation to allow a direct comparison of the equations and results. We refer to their work for the derivation of intermediate quantities, and explicitly write only those equations that are needed to describe the model, to define the physically allowed region of the parameter space (Sec.~\ref{sec:param_space}), or to interpret our results. All equations in this work are expressed in cgs units.

We extend the original model in three ways: (i) we treat the particle injection index $s$ as a free parameter, instead of fixing it through the shock compression ratio of a monatomic gas (Sec.~\ref{sec:gamma_model}); (ii) we compute the total X-ray energy released in the $0.5-8~\mathrm{keV}$ band, to allow a direct comparison with observed flare energetics (Sec.~\ref{subsec:x-ray_model}); and (iii) we find the whole region of the parameter space where the  model assumptions are fulfilled (Sec.~\ref{sec:param_space}).

Although \cite{kimura2023} apply this framework to flares occurring in the Sun, i.e., loops with both footprints anchored to the star, they also discuss the same process for the star--disc magnetic loop scenario in LMYSOs. Indeed, the sequence of magnetic reconnection, termination shock formation, particle acceleration, chromospheric evaporation, and hadronuclear interactions can operate as far as one of the feet of the loop reaches the star, independently of which structure fixes the second foot. In this work, we use this freedom to model the \gama-ray emission without the need of knowing the exact magnetic configuration (either a coronal or a star--disc loop) in the LMYSO source.

\subsection{\gama{}-ray emission}
\label{sec:gamma_model}

According to this scenario, the resulting \gama-ray emission requires the occurrence of two different processes in separate regions: particle acceleration at the termination shock and hadronic interactions within the magnetic loop. The emission is determined by the energy distribution of the relativistic protons confined in the loop, $N_{E_\mathrm{p}} = dN / dE_\mathrm{p}$, whose evolution can be described by the transport equation. In this work, we adopt the one-zone approximation so that the transport equation for the proton reads as \citep[\textit{e.g.}][]{Ginzburg1964}

\begin{equation}
    \frac{\partial N_{E_\mathrm{p}}}{\partial t} + \frac{\partial}{\partial E_\mathrm{p}} \left( \dot{E}_\mathrm{p} N_{E_\mathrm{p}} \right) = - \frac{N_{E_\mathrm{p}}}{t_\mathrm{esc}} + \dot{N}_{E_\mathrm{p},\mathrm{inj}},
    \label{eq:transport}
\end{equation}

\noindent where $E_\mathrm{p}$ is the proton energy, $\dot{N}_{E_\mathrm{p},\mathrm{inj}}$ represents the particle injection rate at $E_\mathrm{p}$, $\dot{E}_\mathrm{p} = E_\mathrm{p} / t_\mathrm{cool}$ accounts for energy loss rate with cooling timescale $t_\mathrm{cool}$, and $t_\mathrm{esc}$ is the timescale over which protons escape the radiation region.

Regarding the injection term, following \cite{kimura2023} we assume that protons are accelerated in the termination shock and then advected
to the ﬂare loop by turbulent motions. The maximum proton energy follows from equating the acceleration time in the Bohm regime \citep[][Eq. 15]{kimura2023} with the advection time given by

\begin{equation}
t_\mathrm{sh} \approx \frac{\eta_\mathrm{rec} \sqrt{4 \pi m_\mathrm{p}}}{f_\mathrm{adv}} B_\mathrm{rec}^{-1} n_\mathrm{rec}^{1/2} l_\mathrm{loop},
\end{equation}

\noindent whit $B_\mathrm{rec}$ and $n_\mathrm{rec}$ the magnetic field strength and the number density in the coronal region, respectively, $l_\mathrm{loop}$ is the semi-length of the magnetic loop, measured from one footpoint to the top. $\eta_\mathrm{rec}$ is the reconnection rate, $m_\mathrm{p}$ is the proton mass, and $f_\mathrm{adv}$ is the ratio of advection-to-Alfvén velocity. The maximum energy reached by protons is obtained by equating the acceleration time, $t_\mathrm{acc}$, and the advection time, $t_\mathrm{sh}$,

\begin{equation}
    E_{\mathrm{p}, \mathrm{max}} \approx \frac{3 e \eta_\mathrm{rec}}{20 \xi f_\mathrm{adv} c \sqrt{4 \pi m_\mathrm{p}}} B_\mathrm{rec}^2 n_\mathrm{rec}^{-1/2} l_\mathrm{loop},
\end{equation}

\noindent
where $e$ is the elementary charge unit, $\xi$ is the Bohm factor, and $c$ is the speed of light. We also assume that accelerated particles are injected into the loop following a power-law distribution $\dot{N}_\mathrm{E_p, inj} \propto E_\mathrm{p}^{-s}$. \citet{kimura2023} fix the value of the injection index as

\begin{equation}
    s = \frac{r+2}{r-1},
    \label{eq:inj_index}
\end{equation}

\noindent with $r$ the compression ratio of the shock, given by \cite{Blandford1987}

\begin{equation}
  r = \frac{1+\gamma}{\gamma -1 + 8\pi \gamma k_\mathrm{B} \left( 2 \kappa_0 \sqrt{4\pi m_\mathrm{p}}\right)^{-2/7} B_\mathrm{rec}^{-8/7} n_\mathrm{rec}^{6/7} l_\mathrm{loop}^{2/7}}, 
  \label{eq:compression_ratio}
\end{equation}

\noindent where $\gamma$ is the specific heat ratio,  $\kappa_0 \sim 10^{-6}\,\mathrm{erg\, cm}^{-1}\, \mathrm{s}^{-1}\,\mathrm{K}^{-7/2}$ the Spitzer thermal conduction coefficient, and $k_\mathrm{B}$ the Boltzmann constant.

\cite{kimura2023} adopt $\gamma = 5/3$, appropriate for a monatomic ideal gas. In this case, the compression ratio is $r<4$, so Eq.~\ref{eq:inj_index} yields $s>2$ everywhere in the allowed parameter space. As we will show in Sec.~\ref{sec:results_gamma}, this value of $s$ is at odds with the $\gamma$-ray data we want to reproduce. However, the theoretical limit $s > 2$ is not universal, since it depends on the thermodynamic state of the gas: for a lower effective adiabatic index, the strong-shock compression ratio is larger and harder spectra become possible (\textit{e.g.} $s > 1.5$ for $\gamma=4/3$). Such a reduction of the effective adiabatic index can occur when the pressure of the accelerated particles or radiation is dynamically relevant, \citep[\textit{e.g.}][]{biermann2001, malkov2001}. Since the state of the gas at the termination shock is uncertain, we follow the common practice used when modelling non-thermal processes in astrophysical scenarios \citep[\textit{e.g.}][]{Pepe2015, escobar2021, Kantzas2021} and treat $s$ as a free parameter. 

The normalisation of the injection term is set by requiring that the total injected power equals a fraction $\epsilon_\mathrm{p}$ of the power released by reconnection \citep[][Eq. 18]{kimura2023}. Once injected, the relativistic protons are trapped in the loop by magnetic mirroring, from where particles with small pitch angles can escape in a timescale 

\begin{equation}
    t_\mathrm{esc} \approx \frac{\eta_\mathrm{turb}}{c} l_\mathrm{loop},
    \label{eq:t_esc}
\end{equation}

\noindent with $\eta_\mathrm{turb}$ the turbulence strength parameter.

Finally, relativistic protons that remain in the magnetic loop can lose energy when interacting with cold protons from the evaporated plasma within the loop. We consider only hadronuclear interactions, since it is the dominant process. The cooling timescale is given by

\begin{equation}
    t_\mathrm{cool} \approx \frac{16 \pi k_\mathrm{B}}{3 c \sigma_\mathrm{pp} \kappa_\mathrm{pp} (2 \kappa_0)^{2/7} (4 \pi m_\mathrm{p})^{1/7}}  B_\mathrm{rec}^{-8/7} n_\mathrm{rec}^{-1/7} l_\mathrm{loop}^{2/7},
    \label{eq:t_cool}
\end{equation}

\noindent with $\sigma_\mathrm{pp} \sim 30~\mathrm{mb}$ and $\kappa_\mathrm{pp} \sim 0.5$ the cross section and the inelasticity for proton-proton inelastic collisions (p-p), respectively. 

Using these equations, we solved the transport equation numerically to obtain the steady-state proton energy distribution, i.e. we solved Eq.~\ref{eq:transport} dropping the time-derivative term. We then computed the \gama{}-ray SED by convolving the latter with the \gama{}-ray emissivity prescription presented by \citet{aharonian2000}, using the parametrisation of the inelastic cross-section from \citet{kafexhiu2014}. To obtain the spectral luminosity, the resulting \gama{}-ray emissivity was multiplied by the effective volume of the loop, $V = f_\mathrm{nl} f_\mathrm{vol} l_\mathrm{loop}^3$, where $f_\mathrm{nl}$ is the ratio between the length of the magnetic neutral line and the loop semi-length (see Fig.~\ref{fig:flare_scheme}), and $f_\mathrm{vol}$ is the volume filling factor of the evaporation plasma in the loop tube.

The emissivity of the hadronic \gama-ray radiation is determined by the properties of the reconnection region and the magnetic structure confining the particles. In particular, from the equations given above, we can see that three physical quantities dominate the model: the strength of the magnetic field in the coronal region, $B_\mathrm{rec}$, the number density of cold particles in the coronal region, $n_\mathrm{rec}$, and the magnetic loop semi-length, $l_\mathrm{loop}$. These parameters jointly determine the physical conditions within the acceleration and radiation region, including the particle acceleration efficiency, cooling and escape timescales, confinement properties, maximum particle energies, and the efficiency of hadronuclear interactions responsible for the resulting \gama-ray emission. We therefore choose them, together with $s$, as the free parameters of the model. The values adopted for the remaining parameters are the same as \cite{kimura2023} and are listed in Table~\ref{tab:fixed_params}.

\begin{table}
    \centering
    \begin{tabular}{cc}
        \hline
        Parameter & Value \\
        \hline
        $f_\mathrm{nl}$           & 1.0  \\
        $\epsilon_\mathrm{p}$     & 0.004  \\
        $\eta_\mathrm{rec}$       & 0.032 \\
        $f_\mathrm{vol}$          & 0.3  \\
        $\eta_\mathrm{turb}$      & 10\\
        $f_\mathrm{adv}$          & 1.0 \\
        $\xi$                     & 2.0 \\
        $\epsilon_\mathrm{e} / \epsilon_\mathrm{p}$ & 0.032 \\
        $f_\mathrm{h}$            & 1.0   \\
        \hline
    \end{tabular}
    \caption{Adopted values for fixed parameters (see the text for their definition). The effect of the variation of $\epsilon_\mathrm{p}$ is explored in Sec.~\ref{sec:epsilon_variation}.}
	\label{tab:fixed_params}
\end{table}

\subsection{X-ray emission}
\label{subsec:x-ray_model}

In addition to the hadronic \gama{}-ray emission described above, the flare also produces X-ray radiation through two processes from different particle populations: synchrotron emission from the relativistic electrons accelerated at the termination shock and thermal bremsstrahlung from the evaporated plasma.

Chromospheric evaporation fills the loop with plasma whose temperature, $T_\mathrm{evap}$, is set by the balance between reconnection heating and conductive cooling, and whose density, $n_\mathrm{evap}$, follows from pressure balance with the reconnecting magnetic field \citep[][Eqs. 5 and 6, respectively]{kimura2023}. We compute the thermal free–free emissivity of this plasma using the standard expression for optically thin bremsstrahlung \citep{rybicki1979}, assuming a constant Gaunt factor $\bar{g}_\mathrm{ff} \approx 1.2$, as adopted by \cite{yarza2020}. Multiplying the emissivity by the effective volume of the loop, $V$, gives the thermal bremsstrahlung spectral luminosity.

Following \cite{kimura2023}, to compute synchrotron emission we assume that electrons are also accelerated in the shock and then injected into the loop with the a power-law distribution and the same spectral index as protons, which is normalised through a fixed $\epsilon_\mathrm{e}/\epsilon_\mathrm{p}$ ratio (Table \ref{tab:fixed_params}). These electrons follow a transport equation analogous to that of protons (Eq. \ref{eq:transport}), but cool through synchrotron radiation,  which limits their maximum Lorentz factor through the balance between acceleration and synchrotron cooling \citep[][Sec. 4.2 and Eq. 26]{kimura2023}. We solve this transport equation numerically for the steady-state electron distribution, compute the synchrotron emissivity following \cite{finke2008}, and multiply it by the effective volume of the magnetic loop, $V$, to obtain the synchrotron spectral luminosity.

To characterise the X-ray emission of flares, we estimate the total energy emitted in the $0.5-8~\mathrm{keV}$ band, which is used by \cite{Getman2021a} to classify super- and megaflares in observations. For each process, we integrate the corresponding spectral luminosity over the $0.5-8 ~\mathrm{keV}$ range and then multiply it by its characteristic timescale. 

The choice of these timescales is motivated by the temporal evolution of the flare, which can be divided into two stages: an impulsive phase, characterised by rapid magnetic reconnection and efficient particle acceleration, and a gradual phase, during which the heated plasma cools through radiative losses and thermal conduction. The timescale of the impulsive phase can be identified with the duration of the reconnection event and quantified as

\begin{equation}
    t_\mathrm{imp} \approx t_\mathrm{rec} \approx \frac{\sqrt{4 \pi m_\mathrm{p}}}{\eta_\mathrm{rec}} B_\mathrm{rec}^{-1} n_\mathrm{rec}^{-1/2} l_\mathrm{loop}.
    \label{eq:t_imp}
\end{equation}

\noindent The gradual phase develops in a characteristic timescale given by the free-fall time,

\begin{equation}
    t_\mathrm{grad} \approx t_\mathrm{ff} \approx \frac{24 \pi}{8.8 \times 10^{-27}} \frac{k_B^2}{\left(2 \kappa_0 \sqrt{4 \pi m_\mathrm{p}}\right)^{3/7}}  B_\mathrm{rec}^{-5/7} n_\mathrm{rec}^{-3/14} l_\mathrm{loop}^{3/7}.
    \label{eq:t_grad}
\end{equation}

\noindent We therefore associate the synchrotron emission, produced by accelerated particles during the magnetic reconnection event, with the impulsive phase and the bremsstrahlung emission with the cooling timescale of the evaporated thermal plasma. We sum both contributions to obtain the total X-ray energy predicted by the model,

\begin{equation}
    E_\mathrm{X,tot} = L_\mathrm{X,syn} \, t_\mathrm{imp} + L_\mathrm{X,brem} \, t_\mathrm{grad},
    \label{eq:total_x_energy}
\end{equation}

\noindent where $L_{X,\mathrm{syn}}$ and $L_{X,\mathrm{brem}}$ are the synchrotron and bremsstrahlung luminosity integrated in the $0.5 - 8~\mathrm{keV}$ band, respectively.

\section{Parameter space and flaring energetics}
\label{sec:param_space}

As discussed above, the physical properties of the proposed scenario are primarily determined by four quantities: $B_\mathrm{rec}$, $n_\mathrm{rec}$, $l_\mathrm{loop}$, and $s$. Therefore, these variables define the region of the parameter space explored in this work. We adopt broad ranges motivated by observational studies of stellar flares: $B_\mathrm{rec} \in [500; 5000]~\mathrm{G}$ \citep[\textit{e.g.}][]{sokal2020}, $n_\mathrm{rec} \in [10^8; 10^{12}]~\mathrm{cm}^{-3}$ (we adopt the fiducial value from \citealt{kimura2023} and extend the explored range by two orders of magnitude above and below it), $l_\mathrm{loop} \in [10^8; 5 \times 10^{12}]~\mathrm{cm}$ (we consider loop semi-lengths an order of magnitude higher than the largest flares reported by \citealt{Getman2021b}, while extending the parameter space towards lower values to include smaller magnetic loops), $s \in [1.4, 2.5]$ (to include radiation dominated, monatomic gas, and molecular gas regimes). The ranges of all parameters except $s$ extend through several decades, therefore we use $\left(  \log (B_\mathrm{rec} / \mathrm{G}),\: \log (n_\mathrm{rec} / \mathrm{cm}^{-3}), \: \log (l_\mathrm{loop} / \mathrm{cm}), s \right)$ as the free parameters in the numerical implementation of the model, particularly in the MCMC procedure (Sec.~\ref{sec:mcmc}). 
 
We further constrain the parameter space by requiring that the hypotheses underlying the model of \cite{kimura2023} are fulfilled. By doing this, we guarantee that the analytical treatment is valid in the explored space. The hypotheses are as follows:

\begin{enumerate}

    \item \textbf{Formation of a collisionless shock and efficient particle acceleration at the termination shock:} both conditions are satisfied if we require the acoustic Mach number at the termination shock $M_f > \sqrt{5}$ \citep{treumann2009, vink2014}. This can be written as
    \begin{equation}
            M_f \approx \frac{\left(2 \kappa_0 \sqrt{4 \pi m_\mathrm{p}}\right)^{1/7}}{\sqrt{4 \pi \gamma k_\mathrm{B}}} B_\mathrm{rec}^{4/7} n_\mathrm{rec}^{-3/7} l_\mathrm{loop}^{-1/7} > \sqrt{5}.
            \label{mach}
    \end{equation}
    
    \item \textbf{Prompt chromospheric evaporation after reconnection:} to ensure that the chromospheric evaporation takes place immediately after the magnetic reconnection event, the non-thermal electron propagation time ($t_\mathrm{nte} \approx l_\mathrm{loop}/c$) must be comparable to the conductive cooling timescale ($t_\mathrm{cond} \approx \mathrm{max}[t_\mathrm{nte}, (2 \sqrt{4 \pi m_\mathrm{p}})^{5/7} k_\mathrm{B} \kappa_0^{-2/7} B_\mathrm{rec}^{-15/7} n_\mathrm{rec}^{19/14} l_\mathrm{loop}^{9/7}]$). We quantify this assumption by requiring that both timescales differ by less than half an order of magnitude,\footnote{Note that, by definition, $t_\mathrm{cond} \geq t_\mathrm{nte}$.}
    \begin{equation}
        \frac{t_\mathrm{cond}}{t_\mathrm{nte}} < \sqrt{10}.
    \end{equation}
    
    \noindent Additionally, both timescales must be much shorter than the outflow travel time ($t_\mathrm{trav} = \sqrt{4 \pi m_\mathrm{p}} f_\mathrm{h} B_\mathrm{rec}^{-1} n_\mathrm{rec}^{1/2} l_\mathrm{loop}$, with $f_\mathrm{h} = l_\mathrm{rec} / l_\mathrm{loop}$, $l_\mathrm{rec}$ being the position of the reconnection point above the loop top), that is $t_\mathrm{nte},~t_\mathrm{cond} \ll t_\mathrm{trav}$, that we quantify as
    \begin{equation}
    \frac{t_\mathrm{nte}}{t_\mathrm{trav}} < 0.1.
    \label{eq:cond_iib}
    \end{equation}

    \item \textbf{Partial loop filling before the field line reaches the shock:} we also require that a non-negligible fraction of the reconnected loop is already filled with evaporation plasma when the reconnected field line reaches the termination shock. To quantify this, we adopt the condition
    \begin{equation}
        \frac{t_\mathrm{trav}}{t_\mathrm{evap}} > 0.1,
    \end{equation}
    
    \noindent
    where $t_\mathrm{evap}$ is the time required for the evaporation plasma, moving upwards at the sound speed, to fill the loop \citep[][Eq. 10]{kimura2023}.

    \item \textbf{Instantaneous injection of accelerated particles into the flare loop:} the advection timescale ($t_\mathrm{sh}$) must be much shorter than both the reconnection timescale ($t_\mathrm{rec}$) and the cooling timescale of the evaporation plasma ($t_\mathrm{ff}$), quantified as
    \begin{equation}
        \frac{t_\mathrm{sh}}{t_\mathrm{rec}}  < 0.1 \text{, } \frac{t_\mathrm{sh}}{t_\mathrm{ff}}  < 0.1.
        \label{adv_time}
    \end{equation}
    
\end{enumerate}

\begin{figure}
    \centering
    \includegraphics[width=1.0\linewidth]{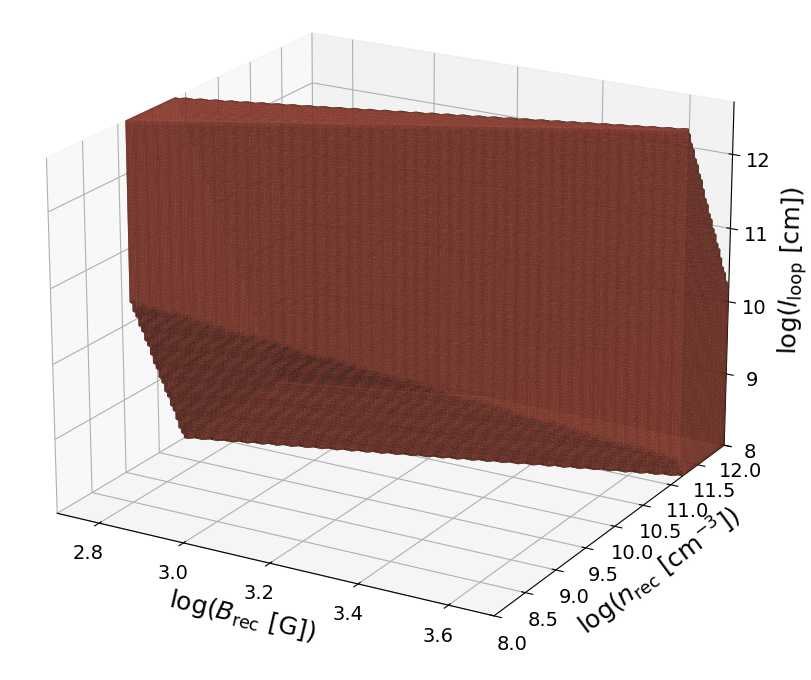}
    \caption{Physically allowed region in the three-dimensional ($\log B_\mathrm{rec}$, $\log n_\mathrm{rec}$, $\log l_\mathrm{loop}$) parameter subspace, where all model conditions are simultaneously satisfied.}
    \label{fig:param_space}
\end{figure}

These criteria provide a quantitative implementation of the hierarchy of timescales assumed in the model \citep[Sec.~2.2 of][]{kimura2023}. To define a region in the parameter space where all of the conditions are satisfied, we first noted that $s$ does not enter any of them, and sampled the three-dimensional subspace $(\log B_\mathrm{rec}, \log n_\mathrm{rec}, \log l_\mathrm{loop})$ with a grid of $N=100$ equally-spaced points per parameter, resulting in $N^3=10^6$ combinations.
We assigned a Boolean value to each voxel in this grid based on whether or not a particular condition is satisfied, resulting in a three-dimensional Boolean matrix for each condition (Eqs.~\ref{mach}--\ref{adv_time}). Then we combined individual matrices using a logical AND operator, therefore obtaining the final Boolean matrix that defines the desired region (Fig.~\ref{fig:param_space}). This procedure allows to describe its complex topology in a way that can be readily and efficiently plugged into the MCMC fitting procedure.

\begin{figure*}
    \centering
    \includegraphics[width=1.0\linewidth]{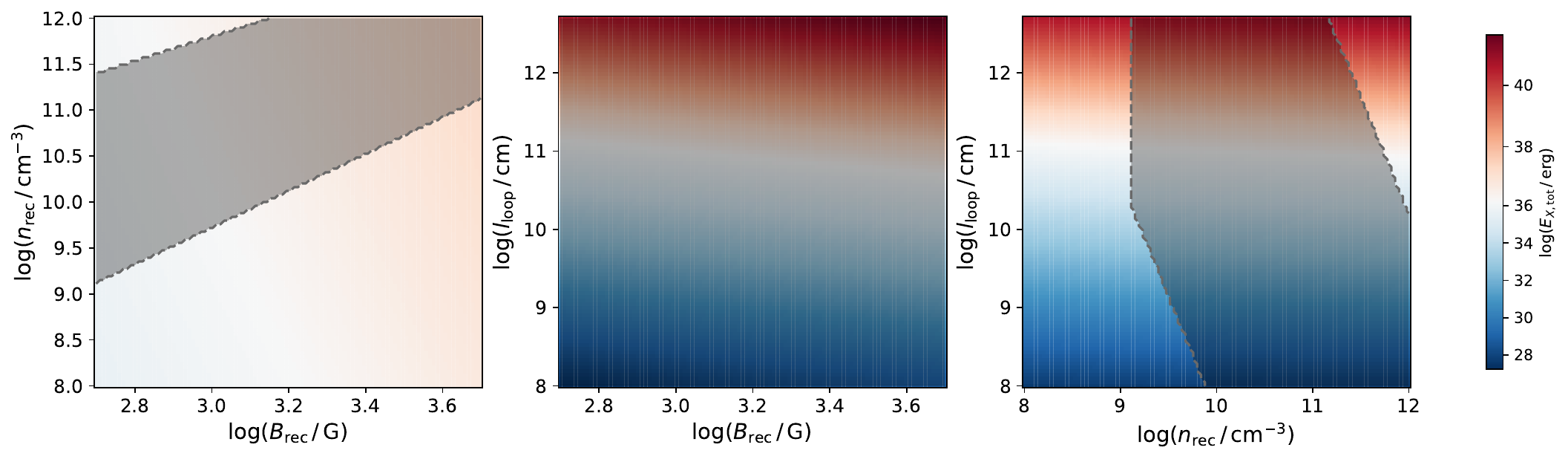}
    \caption{Total X-ray energy, $E_\mathrm{X,tot}$, as a function of the model parameters $(B_\mathrm{rec}, n_\mathrm{rec}, l_\mathrm{loop})$, varying two at a time and fixing the third at its value at the starting point $p_0 = \left(  \log (B_\mathrm{rec,0} / \mathrm{G}),\: \log (n_\mathrm{rec,0} / \mathrm{cm}^{-3}), \: \log (l_\mathrm{loop,0} / \mathrm{cm}) \right) = (3.0, 10.0, 11.0)$. The remaining free parameter has been kept fixed at $s = 2.17$. The colour scale is centred at $\log{(E_\mathrm{X,tot}/\mathrm{erg})}=36.2$, the boundary between super- and megaflares \citep{Getman2021a}. The shaded region enclosed by the grey dashed line shows the projection of the physically allowed region onto each pair of parameters.}
    \label{fig:x-ray_maps}
\end{figure*}

To investigate the ability of the model to reproduce the observed energetics of flares, we explored the variation of the total X-ray energy released as the parameters $(B_\mathrm{rec}$, $n_\mathrm{rec}$, and $l_\mathrm{loop})$ change. We kept the injection index $s$ fixed at a typical reference value of 2.17 because its effect on the X-ray energetics is subdominant. Starting from values in Model~A of \cite{kimura2023}, $p_0 = \left(  \log (B_\mathrm{rec,0} / \mathrm{G}),\: \log (n_\mathrm{rec,0} / \mathrm{cm}^{-3}), \: \log (l_\mathrm{loop,0} / \mathrm{cm}) \right) = (3.0, 10.0, 11.0)$, we varied two parameters at a time, fixing the remaining one. This produced three two-dimensional maps, one for each possible pair of parameters, shown in Fig.~\ref{fig:x-ray_maps}, on which the physically allowed region obtained is overlaid. The colour scale is centred at $\log{(E_\mathrm{X,tot}/\mathrm{erg})} = 36.2$, the boundary between super- and megaflares, so that redder regions correspond to megaflare-like energies and bluer regions to less energetic events. Fig.~\ref{fig:x-ray_maps} shows that $E_\mathrm{X,tot}$ spans over several orders of magnitude across the parameter space, from values well below the superflare regime, modelling low-energy flares, up to the most energetic events ever observed. This indicates that the model is not biased towards producing a specific type of flare, being able to reproduce any type of event. We also observe that, among the three parameters, $l_\mathrm{loop}$ is the one that most affects the X-ray energetics of the simulated flares. 

\section{Application of the model to the \textit{Fermi} source in NGC\,2071}
\label{sec:fitting}

Once established that the full range of observed flaring energetics in X-rays can be described by the model, we assessed whether the model is able to reproduce the data of the only observational candidate of a \gama{}-ray flare in a LMYSO, namely the source in NGC~2071 analysed by \cite{filocomo2023}. As this source was detected only once in over a decade, we used both its \gama{}-ray SED, obtained from $\sim2~\mathrm{yr}$ of \textit{Fermi}-LAT observations, and its light curve, spanning $14.23~\mathrm{yr}$, to constrain the model. In the following subsections, we briefly outline the data and the statistical procedure used to estimate the best-fitting model parameters.

\subsection{Observational data}
\label{sec:fermi_data}

\begin{table}
\begin{tabular}{cccccc}
\hline
Bin & Type & TS &Central energy & Luminosity & Error \\               
 & & & [$\mathrm{GeV}$] & [$\mathrm{erg\, s}^{-1}$] & [$\mathrm{erg\, s}^{-1}$]
\\
\hline
1   & UL & 0.0  & $0.19$  & $<2.62\times 10^{29}$  & --                  \\
2   & UL & 0.0  & $0.79$  & $<1.79\times 10^{29}$  & --                  \\
3   & UL & 0.0  & $3.16$  & $<4.51\times 10^{29}$  & --                  \\
4   & UL & 0.0  & $12.58$ & $<4.07\times 10^{29}$  & --                  \\
5   & D  & 1.71 & $50.11$ & $9.66\times 10^{30}$   & $1.19\times10^{31}$ \\
6   & D  & 9.06 & $221.3$ & $7.40\times 10^{31}$   & $4.54\times10^{31}$ \\
\hline
\end{tabular}
\caption{Observational \textit{Fermi}-LAT data used to fit the model. Column 1 indicates the energy-bin number. Column 2 specifies the data type,  with ``D'' denoting a detection and ``UL'' an upper limit, according to the TS, given in column 3 ($\mathrm{TS} \geq 1$ for detections and $\mathrm{TS} < 1$ for upper limits). Column 4 gives the central energy for each bin. Columns 5 and 6 show the luminosity and its $1\sigma$ error for detections, and the 68\% confidence level luminosity for upper limits.}
\label{tab:data_bins}
\end{table}

For this work, we used the SED obtained from $2~\mathrm{yr}$ of \textit{Fermi}-LAT observations, spanning over the energy range $0.1-500\,\mathrm{GeV}$, which has been divided into six bins. These data are summarised in Table~\ref{tab:data_bins}.

As reported by \citet{filocomo2023}, the significance of the detection of the source is small, therefore we considered data points with a test statistic $\mathrm{TS} \geq 1$ from the \textsc{fermipy} analysis as detections \citep[\textit{c.f.}][]{mattox1996}, whereas we treated those with $\mathrm{TS} < 1$ as upper limits. Under this criterion, we classified the first four bins as upper limits, and the two highest-energy bins as detections. \textit{Fermi}-LAT source catalogues typically require a much stricter significance threshold ($\mathrm{TS}>25$) to report a firm detection \citep[\textit{e.g.}][]{ballet2026}. However, this criterion is designed for identification of new point sources in a blind search over the whole sky. Our aim is, instead, to gather consistent evidence for the case of a particular type of transient, low-luminosity source. The energetics is only part of this evidence, the time behaviour and positional association with a low-frequency counterpart are complementary data that allow us to relax the threshold. We will show later in this section that the statistical behaviour of the detections differs qualitatively from that of the upper limits, thus supporting our choice. 

\subsection{MCMC fitting procedure}
\label{sec:mcmc}

Aiming to extract the maximum available information from the data, including the upper limits, we decided to tackle the model-fitting problem through an MCMC technique based on the Metropolis-Hastings algorithm. This method uses the Bayesian posterior probability density function (PDF) of the free parameters $\vec{\theta}$ given the data $D$ and any previous information $I$,

\begin{eqnarray}
    f_\mathrm{posterior}(\vec{\theta} \vert D, I) = \frac{f_\mathrm{prior}(\vec{\theta} \vert I) f(D \vert \vec{\theta}, I)}{C_{\mathrm{PDF}}},
    \label{eq:posterior_pdf}
\end{eqnarray}

\noindent where $f_\mathrm{prior}(\vec{\theta} \vert I)$ is the prior PDF of the parameter set, representing the degree of belief in $\vec{\theta}$ before the data were taken, $f(D \vert \vec{\theta}, I)$ is the PDF of $D$ given $I$ and $\vec{\theta}$, also called the likelihood of the parameters $\mathcal{L}(\vec{\theta})$, and $C_{\mathrm{PDF}}$ is a normalisation constant that ensures that the posterior probability is normalised to unity. The MCMC method produces a set of samples of the free parameters, distributed as $f_\mathrm{posterior}(\vec{\theta} \vert D, I)$. The best-fitting parameters can be estimated by any measure of the central tendency of this PDF, such as the mode (called maximum a posteriori or MAP), median or mean of the sample. For prior PDFs, we adopted uniform distributions within the physically allowed parameter-space region derived in Sec.~\ref{sec:param_space}, since no preference is presumed to any possible value of the parameters. Under this assumption, the functional form of the posterior PDF is that of the likelihood. 

To determine $\mathcal{L}$, we inverted the usual profile-likelihood scan \citep[\textit{e.g.}][]{mattox1996} used to determine uncertainties in \gama{}-ray analysis. We used \textsc{fermipy} to compute one-sided confidence intervals $L_i(C)$ for the \gama{}-ray luminosity $L_i$ of the source in each energy bin $i$, for a large number of confidence levels $C \in [0.5, 1)$. We then used

\begin{equation}
\ln \mathcal{L}_i - \ln \mathcal{L}_\mathrm{i,max} = -\left[ \mathrm{erf}^{-1} \left( 2\,C(L_i) - 1 \right) \right]^2,
\label{eq:loglike_vs_CL}
\end{equation}

\noindent
to recover the likelihood for each bin $\mathcal{L}_i(L_i)$, up to unknown constants $\ln \mathcal{L}_{i,\mathrm{max}}$, representing the maximum likelihood values, which we disregard because they have no effect on the result of the parameter estimation problem. The total likelihood of the \gama{}-ray data is then

\begin{equation}
\mathcal{L}_\gamma(L_1, ..., L_6) = \prod_{i=1}^6 \mathcal{L}_i(L_i).
\label{eq:gamma_like}
\end{equation}

\noindent
Since the model luminosities $L_i$ are unique for any set of parameters, $\mathcal{L}_\gamma (\vec \theta) \equiv \mathcal{L}_\gamma (L_1(\vec \theta), ..., L_6(\vec{\theta}))$ can be used as the definition of the likelihood of the parameters. Note that the profile-likelihood scan uses a Gaussian approximation to compute $C$ from $\mathcal{L}$, and that we inverted it (Eq.~\ref{eq:loglike_vs_CL}) using the same approximation. Therefore, our procedure recovers the exact $\mathcal{L}_\gamma (L)$ computed by \textsc{fermipy} from raw data \citep[Eqs.~$3-6$ of][]{mattox1996}, in spite of whether the Gaussian approximation is fulfilled or not.

\begin{figure}
    \centering
    \includegraphics[width=\columnwidth]{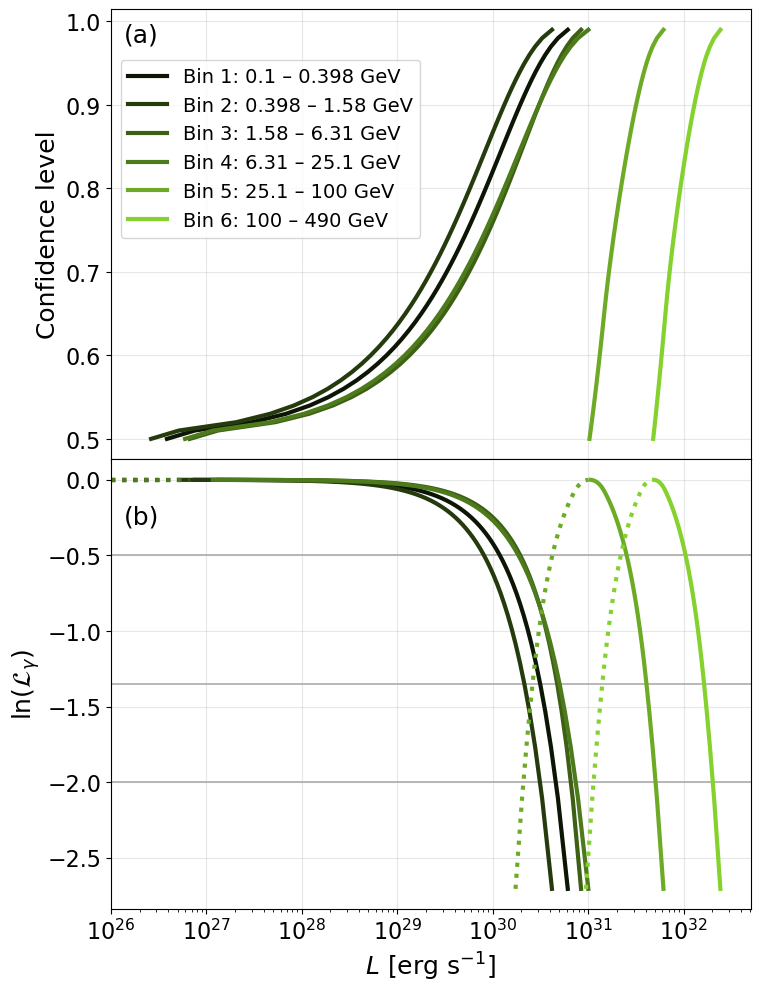}    
    \caption{(a) Confidence level vs. \gama{}-ray luminosity for each energy bin. The relation is evaluated for $C \geq 0.5$. (b) \gama{}-ray log-likelihood ($\ln \mathcal{L}_\gamma$, Eq.~\ref{eq:loglike_vs_CL}) vs. luminosity for each energy bin. Solid lines show the relation for $\mathrm{C} \geq 0.5$, while dotted lines show the assumed extension for luminosities corresponding to $\mathrm{C} < 0.5$. For upper limits, the likelihood is assumed to remain constant, whereas for detections, the relation is extended assuming symmetry around $\mathrm{C}=0.5$. The three horizontal lines indicate the 68.3\%, 90\%, and 95.4\% confidence levels, respectively, for detections, and the 84.2\%, 95\%, and 97.7\% confidence levels, respectively, for upper limits.}
    \label{fig:l_cl_likelihood}
\end{figure}

Fig.~\ref{fig:l_cl_likelihood}a shows the dependence of $\mathcal{L}_i(L_i)$ obtained from the profile-likelihood scan on the model luminosity, for the six energy bins. The two highest-energy bins show a steeper dependence on $L_i$, quickly decreasing from their maxima, which translates into a precise (within an order of magnitude) determination of the luminosities. This supports our choice to treat them as detections rather than upper limits. Their profiles are consistent with a Gaussian likelihood with the parameters of Table~\ref{tab:data_bins}. We therefore assumed Gaussian profiles to extend their $\mathcal{L}_i(L_i)$ curves to luminosities outside those computed from confidence intervals (see Fig.~\ref{fig:l_cl_likelihood}b). For the four lowest-energy bins, the $\mathcal{L}_i$ show a slow decline through several orders of magnitude in luminosity, implying that the latter is not well constrained. They also show a plateau towards low luminosities, which suggests that the data provide little or no information far below the luminosities that correspond to high $C$. This is consistent with our classification of these data as upper limits. To quantify this fact while extending $\mathcal{L}_i$ to the whole luminosity range, we kept them constant and equal to their leftmost value at low luminosities (see Fig.~\ref{fig:l_cl_likelihood}b). For high luminosities we apply the same procedure used for detections.

\begin{figure}
    \centering
    \includegraphics[width=\columnwidth]{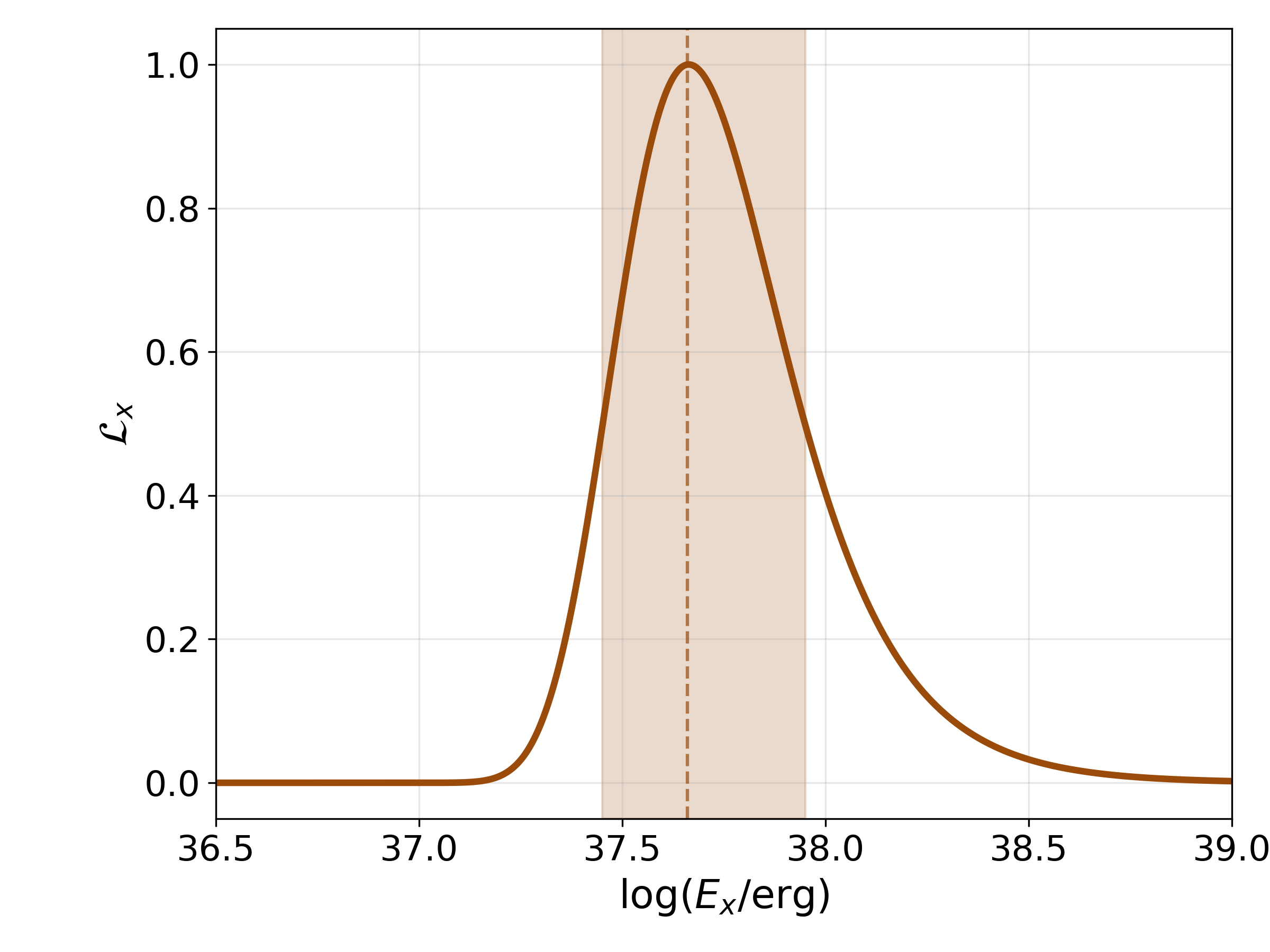}    
    \caption{X-ray likelihood ($\mathcal{L}_\mathrm{X}$) as a function of $\log E_x$. The dashed vertical line marks the maximum ($\log E_\mathrm{X}/\mathrm{erg} = 37.66$) and the shaded band shows the 90\% credible interval, $\log E_\mathrm{X}/\mathrm{erg} = [37.45-37.95]$.}
    \label{fig:x_likelihood}
\end{figure}

\citet{filocomo2023} also analyse the light curve of the source, from which they obtain the likelihood of the frequency $\nu$ of flare events driving the \gama{}-ray emission in the region of NGC~2071. Using the observed relation between $\nu$ and the cumulative distribution (CDF) of the total X-ray energy $E_\mathrm{X}$ emitted by a flare \citep{Getman2021a}, \citet{filocomo2023} derive the likelihood of the minimum X-ray energy $E_\mathrm{X,min}$ emitted by the source. They also show that the observed emission most likely comes from a single flaring event. Based on the same power-law model of the CDF of $E_\mathrm{X}$ used by \citet{Getman2021a}, we derived the relation between $\nu$ and the PDF of $E_\mathrm{X}$ and applied the same procedure of \cite{filocomo2023} to obtain the likelihood $\mathcal{L}_\mathrm{X}$ of $E_\mathrm{X}$, see Fig.~\ref{fig:x_likelihood}. We combined this likelihood with that computed from \gama{}-ray luminosities to obtain the total likelihood

\begin{equation}
\mathcal{L}_\mathrm{tot}(L_1, ..., L_6, E_\mathrm{X}) = \mathcal{L}_\gamma(L_1, ..., L_6)\, \mathcal{L}_\mathrm{X}(E_\mathrm{X}),
\label{eq:tot_like}
\end{equation}

\noindent
which we use to constrain the model. Although derived from \gama{}-ray data, $\mathcal{L}_\mathrm{X}$ is independent of $\mathcal{L}_\gamma$ because it uses detection time intervals, and not the luminosities of the source.

\section{Results and inferred parameters}
\label{sec:results}

We fit the model to the \textit{Fermi}-LAT data of NGC\,2071 using the MCMC procedure. The free parameters are the three quantities that dominate the physical conditions in the flaring regions, $\log (B_\mathrm{rec} / \mathrm{G})$, $\log (n_\mathrm{rec} / \mathrm{cm}^{-3})$ and $\log(l_\mathrm{loop} / \mathrm{cm})$, and the particle injection index $s$. All remaining parameters are fixed to the values in Table~\ref{tab:fixed_params}. Priors are uniform within the physically allowed region of Sec.~\ref{sec:param_space} and $s$ within the range $[1.4, 2.5]$. We performed the fitting first using the \gama{}-ray likelihood (Eq.~\ref{eq:gamma_like}) and then combining both the X-ray and \gama{}-ray likelihood (Eq.~\ref{eq:tot_like}). In both cases, the chains were started from the parameters of Model~A of \cite{kimura2023}, 
$p_0 = \left(  \log (B_\mathrm{rec,0} / \mathrm{G}),\: \log (n_\mathrm{rec,0} / \mathrm{cm}^{-3}), \: \log (l_\mathrm{loop,0} / \mathrm{cm}), s_0 \right) = (3.0, 10.0, 11.0, 2.17)$. We verified that the choice of the starting point does not affect our results.

\subsection{Using only the \gama{}-ray likelihood}
\label{sec:results_gamma}

\begin{figure*}
    \centering
    \includegraphics[width=0.7\linewidth]{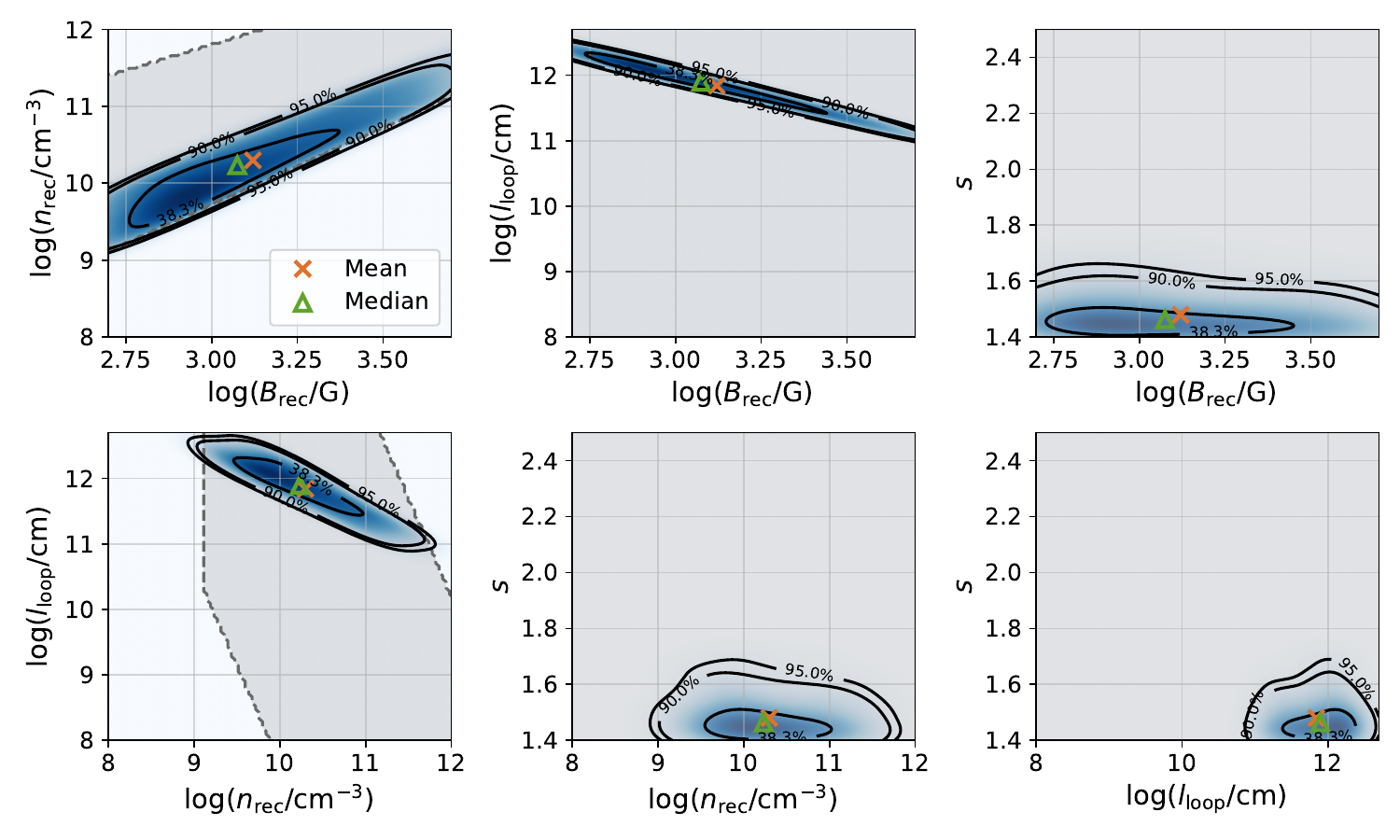}
    \caption{Marginalised posterior distributions of the free parameters obtained using only the $\gamma$-ray likelihood. Black contours enclose the 38.3\%, 90\% and 95\% confidence regions. The mean and median are indicated by the cross and triangle, respectively. The shaded region enclosed by the grey dashed line shows the projection of the physically allowed region onto each pair of parameters.}
    \label{fig:gamma_covar}
\end{figure*}

We first constrained the model using only the \gama{}-ray likelihood, $\mathcal{L}_\gamma$ (Eq.~\ref{eq:gamma_like}). The chain consisted of 20\,000 steps, after a burn-in of 2\,000 steps, with an acceptance ratio of 0.26. Fig.~\ref{fig:gamma_covar} shows the marginalised posterior for every pair of parameters. The posterior is strongly asymmetric, so we adopt the median and the mean of the chain as indicators of the central tendency instead of the MAP. Both lie well inside the bulk of the distribution and they are close to each other. 

The posterior is elongated along a narrow band in the $\log B_\mathrm{rec}- \log n_\mathrm{rec}$ plane and along an anticorrelation between $\log l_\mathrm{loop}$ and both $\log B_\mathrm{rec}$ and $\log n_\mathrm{rec}$. The 38.3\% region spans $\log (B_\mathrm{rec}/\mathrm{G})\simeq 2.8-3.4$, $\log (n_\mathrm{rec}/\mathrm{cm^{-3})\simeq 9.6-10.8}$ and $\log (l_\mathrm{loop}/\mathrm{cm})\simeq 11.5-12.2$, while the 95\% region covers the whole explored range of $B_\mathrm{rec}$. Thus, $B_{\mathrm{rec}}$ is essentially unconstrained on its own. Also, the distribution is close to the lower boundary of the physically allowed region in the $\log B_\mathrm{rec}-\log n_\mathrm{rec}$ plane, which indicates that the conditions of Sec.~\ref{sec:param_space} shape the posterior there (specifically, Eq.~\ref{eq:cond_iib}), since at a given $B_\mathrm{rec}$, lower densities imply a faster outflow, which would reach the termination shock too soon for the non-thermal electrons to drive prompt chromospheric evaporation. The injection index is constrained to hard values. The bulk of the posterior lies at $s \simeq 1.4-1.5$, the 95\% region extends up to $s \simeq 1.7$. The distribution of $s$ is almost independent of $B_\mathrm{rec}$, $n_\mathrm{rec}$, and $l_\mathrm{loop}$. This is expected, since $s$ mainly sets the spectral slope, whereas $B_\mathrm{rec}$, $n_\mathrm{rec}$ and $l_\mathrm{loop}$ set the normalisation and the cutoff.

\begin{figure}
    \centering
    \includegraphics[width=1.0\linewidth]{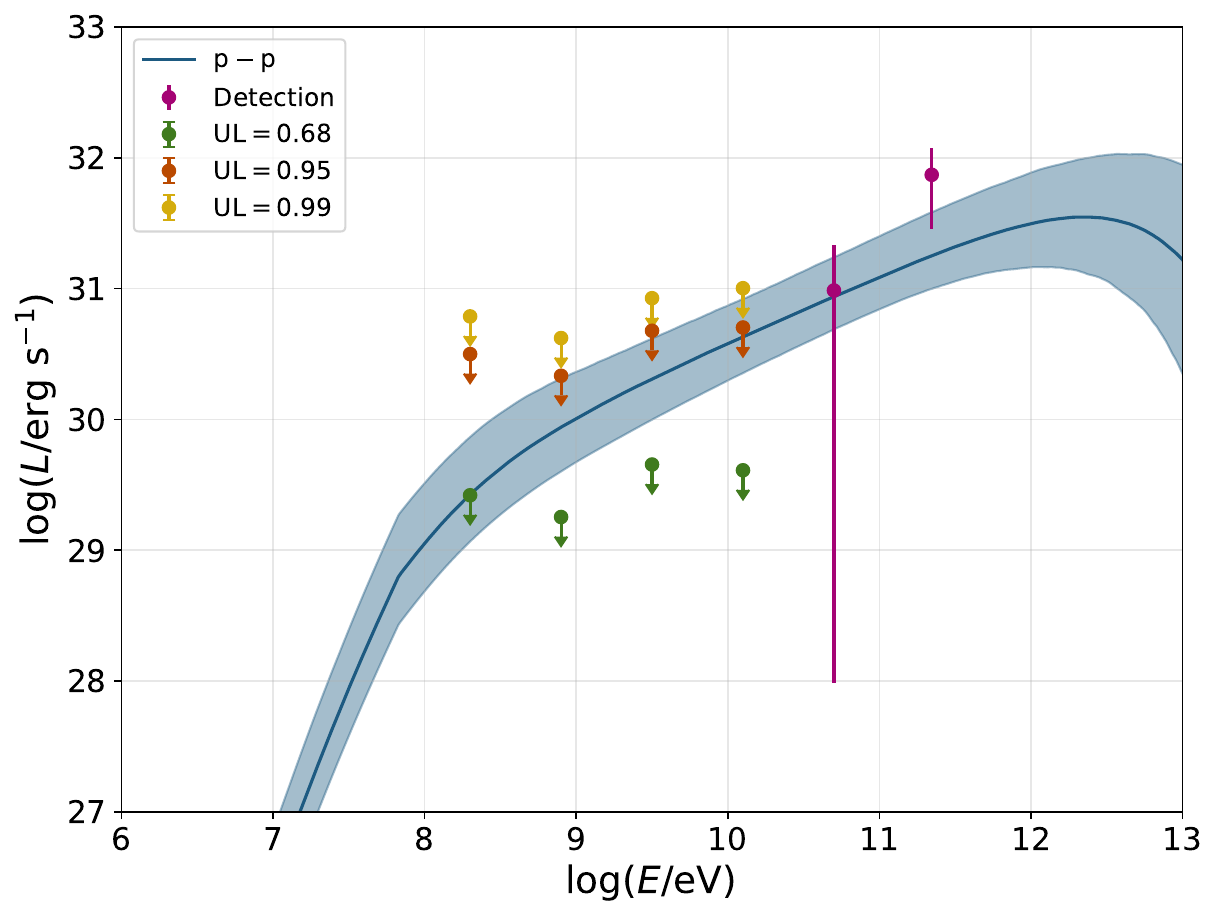}
    \caption{Median $\gamma$-ray SED (solid line) and $2\sigma$ band (shaded band) from all the chain steps after burn-in, for the fit with $\mathcal{L}_\gamma$ only. The \textit{Fermi}-LAT detections (purple circles) and upper limits (green, orange, and yellow arrows for 68\%, 95\%, and 99\% confidence levels, respectively) are shown for comparison.}
    \label{fig:gamma_sed-bands}
\end{figure}

Fig.~\ref{fig:gamma_sed-bands} shows the median \gama-ray SED obtained from all the steps of the chain, together with its $2\sigma$ band. The median spectrum rises up to a maximum at $E \sim 2.1\,\mathrm{TeV}$ with $L_\gamma \sim 3.5\times10^{32}~\mathrm{erg~s^{-1}}$. It goes through the lower-energy detection and lies below the highest-energy one, but the latter is enclosed by the $2\sigma$ band. The median spectrum is above the 68\% upper limits of the second to fourth bins (and practically coincides with the one of the first bin), and below the 95\% and 99\% ones in all the upper-limit bins.

Fig.~\ref{fig:gamma_sed-bands} shows also clearly why values $s > 2$ are not consistent with the data. Since the only timescales in Eq.~\ref{eq:transport}, $t_{\rm esc}$ and $t_{\rm cool}$ (Eqs.~\ref{eq:t_esc} and \ref{eq:t_cool}), do not depend on the proton energy, the steady-state proton distribution below $E_{\rm p,max}$ preserves the injection index, and at energies well above the pion-production threshold, the hadronic photon spectrum follows that of the parent protons. The SED plotted in Fig.~\ref{fig:gamma_sed-bands} is therefore $E^2\,dN/dE \propto E^{2-s}$, which should be flat for $s=2$ and decreasing for $s>2$; only $s<2$ produces a SED that rises with energy like that observed in NGC~2071. This result is robust, despite the low significance of the detections in the high-energy bins. Given the strong upper limits at low energies, the probability that the observed data come from a decreasing SED is negligibly small.

\subsection{Joint \gama{}-ray and X-ray likelihood}
\label{sec:results_gamma-x}

\begin{figure*}
    \centering
    \includegraphics[width=0.7\linewidth]{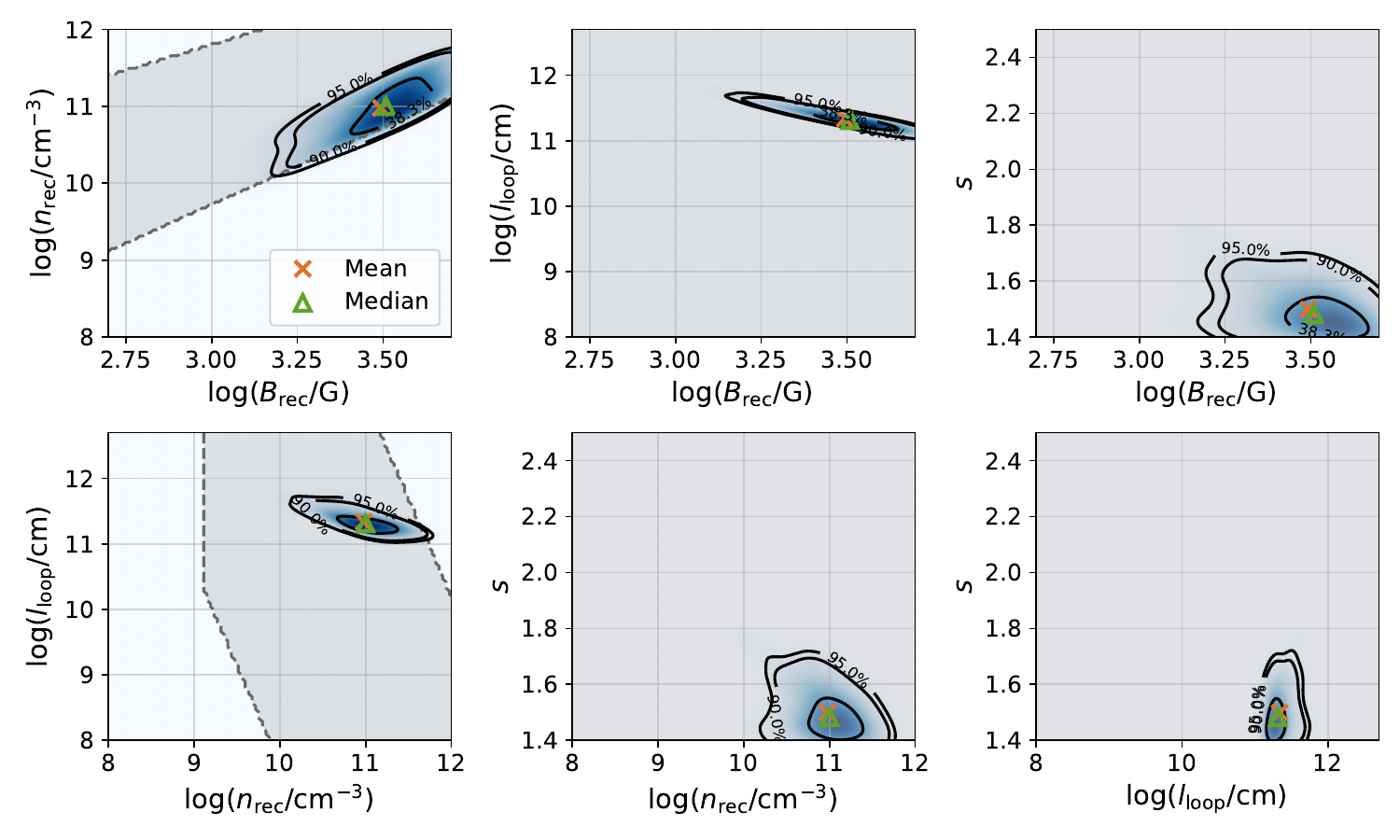}
    \caption{Posterior distributions of the free parameters obtained using the joint X-ray and $\gamma$-ray likelihood, $\mathcal{L}_\mathrm{tot}$. Black contours enclose the 38.3\%, 90\% and 95\% confidence regions. The mean and median are indicated by the cross and triangle, respectively. The shaded region enclosed by the grey dashed line shows the projection of the physically allowed region onto each pair of parameters.}
    \label{fig:gamma-x_covar}
\end{figure*}

We now add the X-ray information derived from the \gama{}-ray light curve through the likelihood $\mathcal{L}_\mathrm{X}$ of the total X-ray energy (Eq.~\ref{eq:tot_like}), keeping the same free parameters, priors, and starting point as in Sec.~\ref{sec:results_gamma}. The chain consisted of 10\,000 steps, after a burn-in of 1\,000 steps, with an acceptance ratio of 0.23. Fig.~\ref{fig:gamma-x_covar} shows the resulting marginalised posterior for every pair of parameters and Table~\ref{tab:gamma-x_stats} summarises its statistics.

\begin{table}
  \begin{tabular}{lcccccc}
    \hline
     & \multicolumn{3}{c|}{$\epsilon_\mathrm{p} = 0.004$}
     & \multicolumn{3}{c}{$\epsilon_\mathrm{p} = 0.04$} \\
    Parameter & Median & Mean & $\sigma$ & Median & Mean & $\sigma$ \\
    \hline
    $\log B_{\rm rec}$ [G]         & 3.51  & 3.49  & 0.12 & 2.96  & 2.96  & 0.14 \\
    $\log n_{\rm rec}$ [cm$^{-3}$] & 11.0  & 10.98 & 0.30 & 10.17 & 10.12 & 0.39 \\
    $\log l_{\rm loop}$ [cm]       & 11.31 & 11.34 & 0.14 & 11.56 & 11.56 & 0.13 \\
    $s$                            & 1.48  & 1.50  & 0.08 & 1.45  & 1.47  & 0.06 \\
    \hline
    $t_{\rm imp}$ [min]            & 47.9  & 51.3  & --   & 116.2 & 110.5 & --   \\
    $t_{\rm grad}$ [min]           & 52.3  & 55.6  & --   & 250.9 & 255.5 & --   \\
    \hline
  \end{tabular}
  \caption{Statistics of the posterior distributions and estimations of the derived times obtained with the joint likelihood $\mathcal{L}_\mathrm{tot}$ for $\epsilon_\mathrm{p} = 0.004$ and $\epsilon_\mathrm{p} = 0.04$. The
  derived times are evaluated at the median and mean parameters.}
  \label{tab:gamma-x_stats}
\end{table}

The X-ray constraint has a strong impact on the posterior. The magnetic field and the density are pushed towards higher values, while the size of the magnetic loop moves to lower values. The injection index remains hard, with a 95\% region extending up to $s \simeq 1.7$. The correlations between parameters are still present, but they act over a much narrower range of $\log B_\mathrm{rec}$, $\log n_\mathrm{rec}$, and $\log l_\mathrm{loop}$.

\begin{figure}
    \centering
    \includegraphics[width=1.0\linewidth]{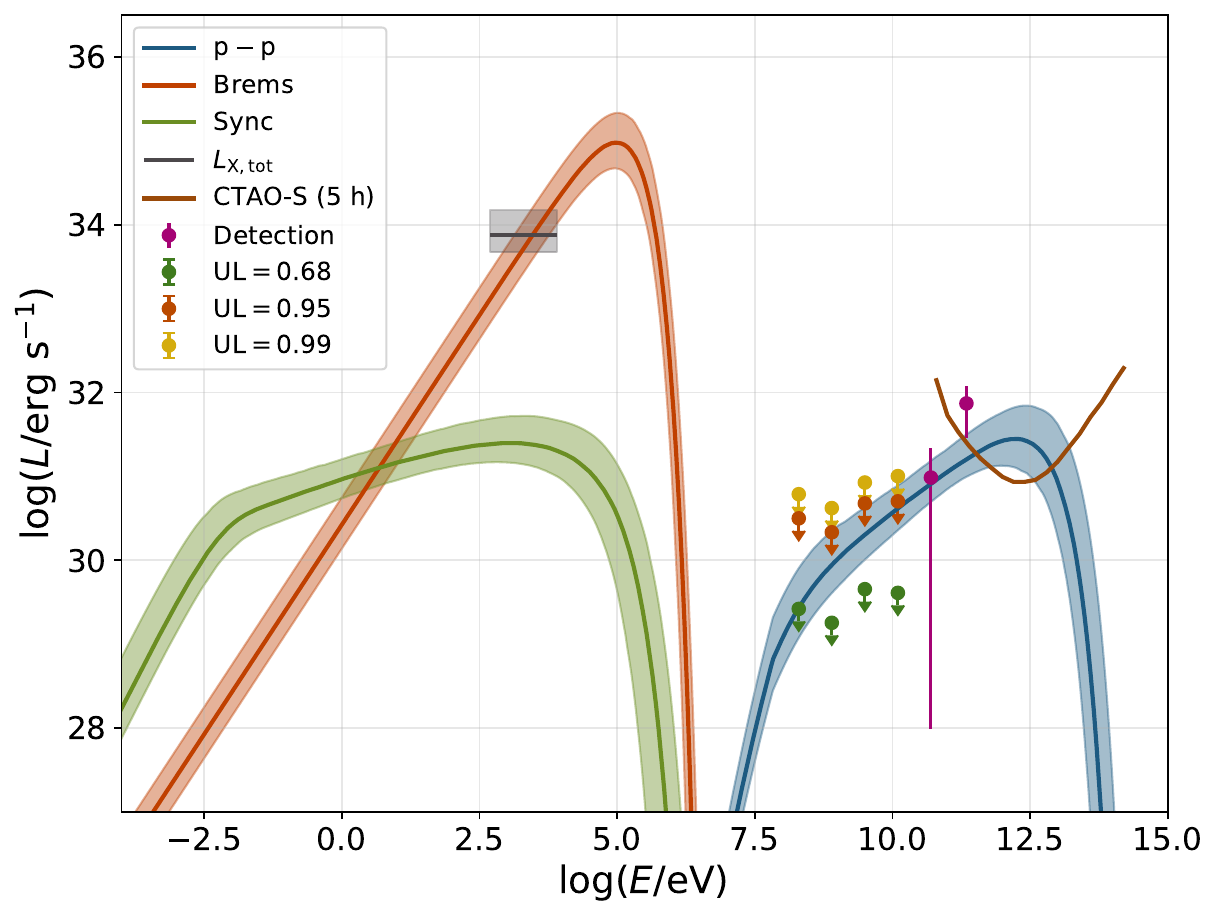}
    \caption{Median SED (solid lines) and $2\sigma$ bands (shaded band) from all the chain steps after burn-in, for the fit with $\mathcal{L}_{\rm tot}$ and $\epsilon_\mathrm{p}=0.004$. The hadronic (proton-proton), thermal bremsstrahlung, and synchrotron components are shown in blue, red, and green, respectively. The horizontal grey segment represents the $0.5-8~\mathrm{keV}$ derived luminosity $L_\mathrm{X,tot}$ (see text for definition) with its $90\%$ credible region. The \textit{Fermi}-LAT detections (purple circles) and upper limits (green, orange, and yellow arrows for 68\%, 95\%, and 99\% confidence levels, respectively) are also shown. The brown curve represents the differential sensitivity of CTAO-South for a $5~\mathrm{h}$ observation at a zenith angle of 20°.}
    \label{fig:gamma-x_sed-bands}
\end{figure}

Fig.~\ref{fig:gamma-x_sed-bands} shows the median SED and its $2\sigma$ band. In the $\gamma$-ray band the model behaves similarly to the one fitted with $\mathcal{L}_\gamma$ alone. The median spectrum reaches its maximum $\gamma$-ray luminosity $L_\gamma \sim 2.7\times10^{31}~\mathrm{erg~s^{-1}}$ at $E \sim 1.7~\mathrm{TeV}$. It also goes through the lower-energy detection and lies slightly below the highest-energy one, whose error bar overlaps the $2\sigma$ band. The curve is also above the 68\% upper limits (except in the first bin, where it practically coincides with it) and below the 95\% and 99\% ones. The hadronic component peaks at TeV energies, where Cherenkov telescopes are most sensitive. For reference, Fig.~\ref{fig:gamma-x_sed-bands} includes the differential sensitivity of CTAO-South for a $5~\mathrm{h}$ observation at a zenith angle of 20°. We chose the southern array because it offers the best sensitivity around $\sim1~\mathrm{TeV}$, and an exposure of $5~\mathrm{h}$ because it is comparable to the duration of a megaflare (the sum of the median rise and decay times of \citealt{Getman2021b} is $\sim 5.3~\mathrm{h}$). Longer exposures are not necessarily better. Even though the longest flares last up to $\sim42~\mathrm{h}$ \citep[summing the largest rise and decay times from][]{Getman2021b}, the flux varies along the event, so averaging over a much longer time dilutes the signal. Notably, a single event like the one modelled here would be detectable by CTAO. However, given the low occurrence of these events \citep[one event every $\sim13~\mathrm{yr}$ for this source,][]{filocomo2023}, detecting one with a pointed instrument is unlikely, since the telescope would need to be observing the source at the right time. Survey-mode missions such as \textit{Fermi} are better suited to search for them.

In the X-ray range, the emission is dominated by thermal bremsstrahlung from the evaporated plasma, which peaks at $E \sim 100~\mathrm{keV}$ with $L_\mathrm{brem} \sim 9.5\times10^{34}~\mathrm{erg~s^{-1}}$, whereas the synchrotron component peaks at $\sim 1~\mathrm{keV}$ with $L_\mathrm{syn} \sim 2.5\times10^{31}~\mathrm{erg~s^{-1}}$. For the median parameters, the luminosity integrated in the $0.5-8~\mathrm{keV}$ band is $L_\mathrm{X} \simeq 1.8 \times 10^{34}~\mathrm{erg~s^{-1}}$, of which only $6.7 \times 10^{31}~\mathrm{erg~s^{-1}}$ comes from synchrotron emission.

To turn these luminosities into energies, we computed the duration of each phase of the flare (Eqs.~\ref{eq:t_imp} and \ref{eq:t_grad}). For the median parameters, the impulsive phase lasts $t_\mathrm{imp} \simeq 48~\mathrm{min}$ and the gradual phase $t_\mathrm{grad} \simeq 52~\mathrm{min}$; both timescales are comparable, and the whole event lasts $\simeq 1.6~\mathrm{h}$ (we analyse these values for the times in Sec.~\ref{sec:epsilon_variation}). Using Eq.~\ref{eq:total_x_energy}, the total energy released in the $0.5-8~\mathrm{keV}$ energy band is $E_\mathrm{X,tot} \simeq 5.8 \times 10^{37}~\mathrm{erg}$, of which more than 99\% is released by the thermal component during the gradual phase. This places the event in the megaflare regime \citep[$10^{36.2} < E_\mathrm{X} < 10^{38}~\mathrm{erg}$, ][]{getman2008a}, as expected given that the model is fitted to the X-ray likelihood derived from \cite{filocomo2023}, which is compatible with a megaflare event.

Finally, just for the purpose of visualisation of the goodness of the fit in the X-ray band, we estimated the luminosity $L_\mathrm{X,tot}$ that would have been observed if the X-ray energy of the flare were released in the model times. We stress that $L_{\rm X,tot}$ (shown as a horizontal segment in Fig.~\ref{fig:gamma-x_sed-bands}) is not an X-ray measurement, as there are no X-ray data for this source. It is an estimate that we build by combining \gama{}-ray observations and the model: the likelihood $\mathcal{L}_\mathrm{X}(E_\mathrm{X})$ is obtained from the observed flare frequency in $\gamma$-rays (Fig.~\ref{fig:x_likelihood}). It gives a median value of $E_\mathrm{X} \simeq 4.6\times10^{37}~\mathrm{erg}$, with a 90\% credible interval of $(2.8, 8.9)\times10^{37}~\mathrm{erg}$. This is the energy that the flare must have released in the $0.5 - 8~\mathrm{keV}$ band for the $\gamma$-ray light curve to be consistent with the observed flare rates. To estimate a luminosity, we divided the energy by the sum of the times predicted by the model. We obtained

\begin{equation}
L_{\rm X,tot} = \frac{E_{\rm X}}{t_{\rm imp} + t_{\rm grad}} \simeq 8\times10^{33}\ {\rm erg\ s^{-1}},
\end{equation}

\noindent
with a confidence band of $(4.8, 15)\times10^{33}~\mathrm{erg~s^{-1}}$. This band only propagates the uncertainty in $E_\mathrm{X}$, the timescales are those of the median parameters. In other words, $L_\mathrm{X,tot}$ is the average luminosity in the $0.5 - 8~\mathrm{keV}$ band that the flare would have if it lasts as long as the model predicts. Including it in Fig.~\ref{fig:gamma-x_sed-bands} is a way to visualise that the fit in the X-ray band (actually performed through energy, not luminosity) is fairly good.

\subsection{Variation of production efficiency of relativistic protons}
\label{sec:epsilon_variation}

In the fits above, the efficiency of production of relativistic protons, $\epsilon_p$, is fixed to 0.004. This is the value adopted by \cite{kimura2023}, who tuned it so that the model reproduces the \textit{Fermi}-LAT $\gamma$-ray spectrum of the impulsive phase of a solar flare. The same description applies to flares associated with star–star and star–disc magnetic loops, since the equations depend only on the physical conditions within the flaring loop. The authors also argue that flares in young stars driven by accretion may be more efficient than solar ones. As we do not assume a particular magnetic configuration for the source, higher efficiencies cannot be discarded. We therefore repeated the joint fit with $\epsilon_p = 0.04$, one order of magnitude higher than our fiducial value, keeping the same free parameters, priors, starting point and likelihood $\mathcal{L}_{\rm tot}$ as in Sec.~\ref{sec:results_gamma-x}. The chain consisted of 10\,000 steps, after a burn-in of 1\,000 steps, with an acceptance ratio of 0.27. Its statistics are summarised in Table~\ref{tab:gamma-x_stats}.

\begin{figure*}
    \centering
    \includegraphics[width=0.7\linewidth]{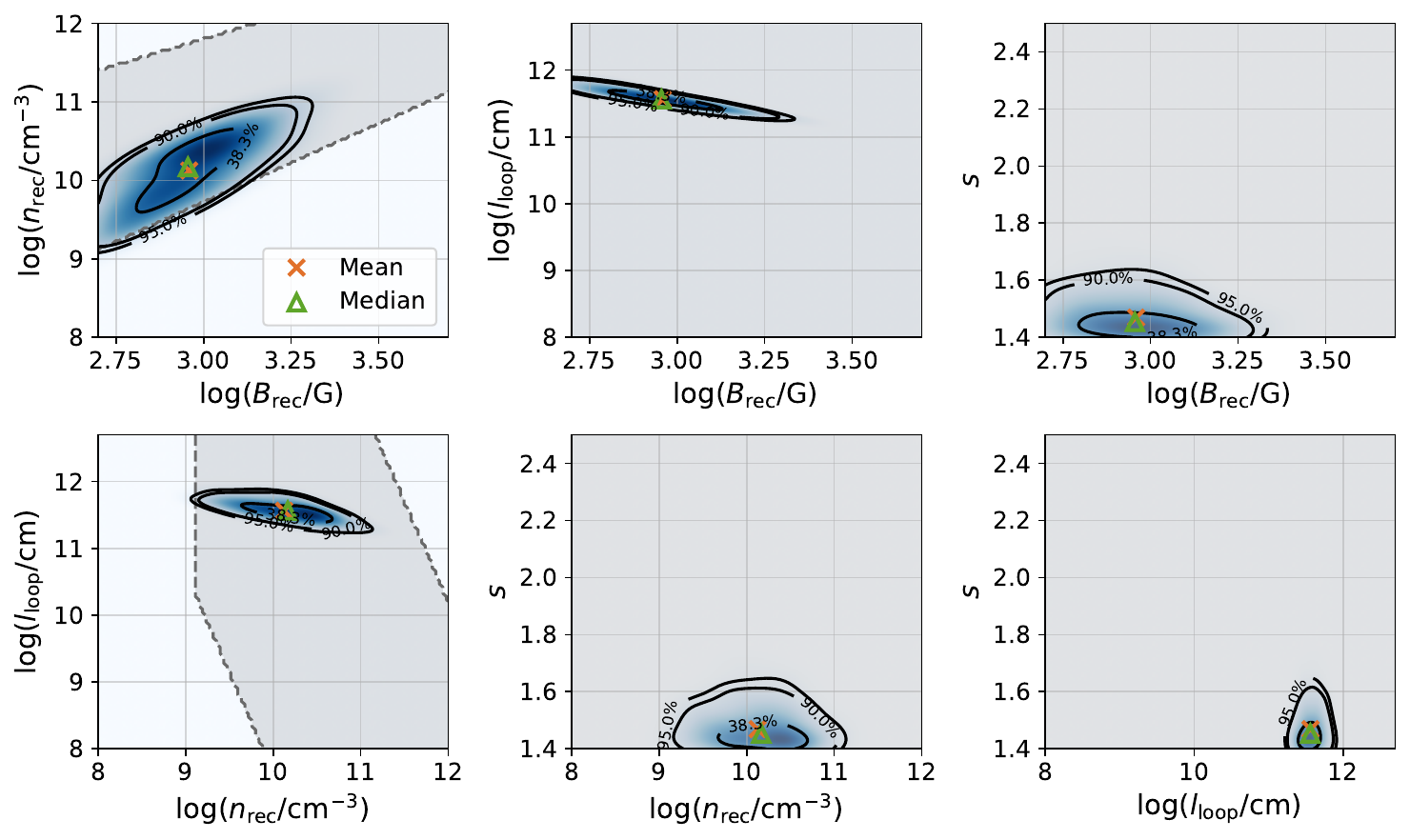}
    \caption{Posterior distributions of the free parameters obtained using the joint X-ray and $\gamma$-ray likelihood for a model with a higher production efficiency of relativistic protons, $\epsilon_\mathrm{p}=0.04$. Black contours enclose the 38.3\%, 90\% and 95\% confidence regions. The shaded region enclosed by the grey dashed line shows the projection of the physically allowed region onto each pair of parameters.
    }
    \label{fig:epsilon_covar}
\end{figure*}

Fig.~\ref{fig:epsilon_covar} shows the resulting posterior for every pair of parameters. Compared with Fig.~\ref{fig:gamma-x_covar}, it keeps the same overall structure, but it is displaced in the parameter space. A higher efficiency moves the posterior towards weaker magnetic fields, lower densities, and longer loops. The injection index remains hard, with a 95\% region extending up to $s \simeq 1.6$, and the width of the posterior and the correlations are similar in both cases.  The median $\gamma$-ray SED obtained with $\epsilon_p = 0.04$ is similar to the one obtained with $\epsilon_p = 0.004$ (Fig.~\ref{fig:gamma-x_sed-bands}).  We also tried $\epsilon_p = 0.1$. The displacement continues in the same direction.

The timescales of the flare also change. For the median parameters of the $\epsilon_p = 0.04$ fit, the impulsive phase lasts $t_\mathrm{imp} \simeq 1.9~\mathrm{h}$ and the gradual phase $t_\mathrm{grad} \simeq 4.2~\mathrm{h}$, so the whole event lasts $\simeq 6.1~\mathrm{h}$. For comparison, the flares in the sample of \cite{getman2008b} have rise times between $0.1-11~\mathrm{h}$, with a median of $\sim1.4~\mathrm{h}$, and decay times between $0.7-31~\mathrm{h}$, with a median of $\sim 3.9~\mathrm{h}$. Identifying $t_{\rm imp}$ with the rise and $t_{\rm grad}$ with the decay, both timescales of the $\epsilon_p = 0.04$ fit lie close to the observed medians, and the sum of the median rise and decay times ($\sim 5.3~\mathrm{h}$) is comparable to the total duration found here. The decay is also expected to be longer than the rise, since the former is set by the cooling of the evaporated plasma and the latter by the reconnection event that drives the flare. This is not the case for $\epsilon_p = 0.004$, for which both timescales are comparable.

The X-ray luminosity in the $0.5-8~\mathrm{keV}$ band is $L_\mathrm{X}\simeq3.2\times10^{33}~\mathrm{erg~s^{-1}}$, a factor $\sim5$ lower than for $\epsilon_\mathrm{p}=0.004$, with almost 97\% coming from thermal bremsstrahlung. Although the flare lasts longer, the total energy released in this band (Eq.~\ref{eq:total_x_energy}), $E_\mathrm{X,tot}\simeq4.8\times10^{37}~\mathrm{erg}$, is slightly lower than the one obtained with the solar-like production efficiency of relativistic protons (Sec.~\ref{sec:results_gamma-x}). In both cases the event lies in the megaflare regime and within the 90\% credible interval of $\mathcal{L}_\mathrm{X}$, as expected, since the fits are constrained by the same X-ray likelihood.

\section{Summary and conclusions}
\label{sec:conclusions}

The only observational candidate to date for a \gama{}-ray flare from a LMYSO was reported by \cite{filocomo2023} as a fading \textit{Fermi}-LAT source in NGC\,2071, detected at $3\sigma$ above $100~\mathrm{GeV}$. From its \gama{}-ray light curve, the authors derived an occurrence rate of one event every $\sim 13~\mathrm{yr}$, which, combined with the X-ray flare frequency of \cite{getman2008a}, implies X-ray energetics in the megaflare regime. That analysis was essentially temporal. On the theoretical side, \gama{}-ray emission from LMYSO flares had been predicted more than a decade ago \citep{delvalle2011}, and the model of \cite{kimura2023} is the most recent and complete description of the process. It is a hadronic model in which protons accelerated at the termination shock of a reconnection event interact with chromospheric plasma evaporated into the flare loop. It was calibrated on a solar flare and used to explore three sample configurations of protostellar star–disc flares, but has so far been tested only against solar data.

The main goal of this work is to test whether the model of \cite{kimura2023} can reproduce the \gama{}-ray emission detected by \textit{Fermi}-LAT in NGC\,2071. We first mapped the full parameter space $(B_\mathrm{rec}, n_\mathrm{rec}, l_\mathrm{loop})$, restricted to the region where the hypotheses underlying the model hold. We then estimated the X-ray energy released by the modelled flares and found that the model can reproduce the whole range of observed flare energies, from small flares to megaflares, so it is not restricted to the megaflare regime. We found that the most influential parameter is the size of the magnetic loop. The model of \cite{kimura2023} yields, however, a particle injection index $s>2$, which is inconsistent with the rising \textit{Fermi}-LAT SED, so we modified it to treat $s$ as a free parameter. With this extended model, we performed a Bayesian MCMC fit mainly in two steps. First, we used only the \gama{}-ray likelihood, which uses the full measured SED, including its upper limits. Then, we required the model to predict the X-ray energy of the flare, determined from the \gama{}-ray light curve. We found that the SED alone constrains the injection index, the density, and the loop semi-length, but leaves the magnetic field essentially unconstrained; whereas the occurrence rate of the flares, which implies a megaflare-like energy release, also restricts the magnetic field and favours stronger fields, higher densities, and shorter loops.

Both fits were performed with a solar-like production efficiency of relativistic protons, $\epsilon_\mathrm{p}$, as calibrated by \cite{kimura2023}. Since flares in young stars may be more efficient, we verified that the \gama{}-ray SED is reproduced similarly well by mechanisms with higher acceleration efficiency, which require weaker magnetic fields and lower densities in the reconnection region, and with longer magnetic loops. This is expected, since when a larger fraction of the energy released by reconnection is converted into relativistic protons, the same \gama{}-ray luminosity can be reached with a smaller energy release. These conditions give the best agreement with observations. The impulsive and gradual phases last $\sim1.9~\mathrm{h}$ and $\sim4.2~\mathrm{h}$, respectively, close to the median rise and decay times observed by \cite{getman2008b}, with the decay longer than the rise, whereas for the solar-like efficiency both timescales are comparable ($\sim50~\mathrm{min}$). For its median parameters we obtain a magnetic field in the reconnection region of $B_\mathrm{rec} \simeq 9.1\times10^2~\mathrm{G}$, a particle density of $n_\mathrm{rec}\simeq1.5\times10^{10}~\mathrm{cm}^{-3}$, a magnetic loop semi-length of $l_\mathrm{loop}\simeq3.6\times10^{11}~\mathrm{cm}$, and an injection index of $s\simeq1.5$. These values yield a value for the total X-ray energy in the $0.5-8~\mathrm{keV}$ energy band released during the event of $E_\mathrm{X,tot}\simeq4.8\times10^{37}~\mathrm{erg}$, well within the megaflare regime.

The median loop semi-length obtained from the higher efficiency scenario, $l_\mathrm{loop}\simeq3.6\times10^{11}~\mathrm{cm}$ ($2.7-4.9 \times 10^{11}~\mathrm{cm}$), corresponds to $2.6~R_\star$ ($1.9-3.5~R_\star$), assuming a stellar radius $R_\star=2~R_\odot$, the reference value adopted by \cite{kimura2023}. Since $l_\mathrm{loop}$ is the semi-length of the loop, its total length is $\simeq 5.2~R_\star$ ($3.9-7.0~R_\star$). This is about three times larger than the loops of the star--disc models of \cite{kimura2023} ($l_\mathrm{loop}\simeq1-1.3 \times 10^{11}~\mathrm{cm}$), in which reconnection takes place at $R_\mathrm{dis}\sim 2~R_\star$. Therefore, a star--disc connection is possible if the loop reaches the disc farther from the star, at a few stellar radii. In contrast, a closed loop of this size anchored to the stellar surface at both ends would be difficult to sustain, so we disfavour a star--star configuration for this event. Nevertheless, this conclusion should be taken with caution, given the approximations and simplifications involved in the modelling, the unknown evolutionary stage of the emitting star, and the inability of observations to constrain $\epsilon_\mathrm{p}$.

Our most striking result is the hard injection index. A rising SED, as observed, requires $s<2$, whereas the shock compression of a monatomic gas ($\gamma=5/3$) yields $s>2$. The data are robust in this respect, as the strong upper limits at low energies make a decreasing SED very unlikely. For a strong shock, the injection index is set by the effective adiabatic index, $\gamma$, and harder spectra requires a lower $\gamma$. The effective $\gamma$ can be lowered if the pressure in the flaring region is dominated by relativistic particles or if radiation contributes significantly to it \citep[\textit{e.g.}][]{biermann2001, malkov2001}. However, values of $s<1.5$ would require an even lower effective $\gamma$. This is not expected from $\mathrm{H}_2$ dissociation either, since this process operates at temperatures $\sim 2000~\mathrm{K}$ \citep[\textit{e.g.}][]{masunaga2000}, whereas the plasma at the termination shock is fully ionised ($T \sim 10^9~\mathrm{K}$, for the median values of free parameters). Although our fit does not constrain $\gamma$ directly, since $s$ is a free parameter, the data are inconsistent with the standard shock compression of a monatomic gas. Finally, the lower limit of the inferred $s$ is set by the lower boundary of the explored range ($s\geq1.4$). If the parameter space were extended, the model would yield lower values of $s$.

Our results can be improved in several ways. The main limitation is the large uncertainty of the detections in the SED. Better luminosity estimates would tighten the constraints with the same analysis. A second limitation is that sources like this one are hard to find. The \textit{Fermi} catalogues are built from time-integrated data and require a high detection significance ($\mathrm{TS}>25$), so low-luminosity transients that are active only over short periods would be diluted in the data and would not be included \citep{filocomo2023}. Indeed, it was necessary to relax this threshold to include the source in NGC\,2071, and similar sources will remain unexplored until \gama{}-ray instruments become more sensitive. 

Since the best-fitting SED rises up to $\sim\mathrm{TeV}$ energies, observations in that band are a natural next step. The sensitivity of CTAO-South for a $5~\mathrm{h}$ observation lies below the peak of the predicted SED for both values of $\epsilon_\mathrm{p}$ explored here (0.004 and 0.04), so CTAO would be an adequate instrument to detect a single event like the one modelled here. In contrast, \cite{kimura2023} found that, for the same solar-like efficiency ($\epsilon_\mathrm{p}=0.004$), $\sim180$ flares would need to be stacked for a CTAO detection, mainly because their softer injection index ($s \sim 2.1$) places the hadronic peak well below TeV energies. However, the low flare rate (one event every $\sim13~\mathrm{yr}$ for NGC\,2071) makes blind detections with pointed instruments unlikely, since CTAO would need to be observing the source during the event. Neither a deeper nor a longer exposure would compensate for this, because the emission is confined to a single short episode and would be diluted. Such rare events are better sought with survey-mode missions like \textit{Fermi}, which scan the whole sky continuously, whereas a pointed instrument would need to be looking at the right place at the right time.

Further progress could come from applying the same approach to other unidentified \textit{Fermi} sources. A systematic search for such transients is still lacking. Machine-learning techniques could be used to select candidates among the unassociated sources near SFRs, and to build light curves automatically to look for behaviour similar to that of NGC\,2071: a hard spectrum and emission confined to a single short episode. A larger sample would also allow us to explore the parameters we kept fixed, such as $\epsilon_\mathrm{p}$, and to test whether the preference for $s<2$ is common to the whole population.

In summary, our results provide quantitative constraints on the physical conditions and particle acceleration mechanism in the only known candidate of a \gama{}-ray flare from a LMYSO. We expect that this first step drives further observational and theoretical research to improve our knowledge of these elusive events. 

\section*{Acknowledgements}

We thank the anonymous referee for the careful reading of the manuscript and constructive comments that substantially improved the clarity of this work.

\section*{Data Availability}

The \textit{Fermi}-LAT data used in this work are publicly available from the Fermi Science Support Center. The analysis products and the model code will be shared on request to the corresponding author.



\bibliographystyle{mnras}
\bibliography{agostina} 

@string{apj = {ApJ\}}

@string{apjs = {ApJS\}}

@string{araa = {ARA\&A\}}

@string{memsai = {Mem. Soc. Astron. Ital.\}}

@string{mnras = {MNRAS\}}

@string{physrep = {PhysRep\}}

@STRING{apj = {ApJ\ }}

@STRING{apjs = {ApJS\ }}

@STRING{araa = {ARA\&A\ }}

@STRING{memsai = {Mem. Soc. Astron. Ital.\ }}

@STRING{mnras = {MNRAS\ }}

@STRING{physrep = {PhysRep\ }}

@ARTICLE{Getman2021a,
       author = {{Getman}, Konstantin V. and {Feigelson}, Eric D.},
        title = "{X-Ray Superflares from Pre-main-sequence Stars: Flare Energetics and Frequency}",
      journal = {\apj},
         year = 2021,
        month = jul,
       volume = {916},
       number = {1},
          eid = {32},
        pages = {32},
          doi = {10.3847/1538-4357/ac00be},
archivePrefix = {arXiv},
       eprint = {2105.04768},
 primaryClass = {astro-ph.SR},
       adsurl = {https://ui.adsabs.harvard.edu/abs/2021ApJ...916...32G}
}

@ARTICLE{Getman2021b,
       author = {{Getman}, Konstantin V. and {Feigelson}, Eric D. and {Garmire}, Gordon P.},
        title = "{X-Ray Superflares from Pre-main-sequence Stars: Flare Modeling}",
      journal = {\apj},
         year = 2021,
        month = oct,
       volume = {920},
       number = {2},
          eid = {154},
        pages = {154},
          doi = {10.3847/1538-4357/ac1746},
archivePrefix = {arXiv},
       eprint = {2106.08262},
 primaryClass = {astro-ph.SR},
       adsurl = {https://ui.adsabs.harvard.edu/abs/2021ApJ...920..154G}
}

@ARTICLE{feigelson1999,
       author = {{Feigelson}, Eric D. and {Montmerle}, Thierry},
        title = "{High-Energy Processes in Young Stellar Objects}",
      journal = {\araa},
         year = 1999,
        month = jan,
       volume = {37},
        pages = {363-408},
          doi = {10.1146/annurev.astro.37.1.363},
       adsurl = {https://ui.adsabs.harvard.edu/abs/1999ARA&A..37..363F}
}

@ARTICLE{favata2005,
       author = {{Favata}, F. and {Flaccomio}, E. and {Reale}, F. and {Micela}, G. and {Sciortino}, S. and {Shang}, H. and {Stassun}, K.~G. and {Feigelson}, E.~D.},
        title = "{Bright X-Ray Flares in Orion Young Stars from COUP: Evidence for Star-Disk Magnetic Fields?}",
      journal = {\apjs},
         year = 2005,
        month = oct,
       volume = {160},
       number = {2},
        pages = {469-502},
          doi = {10.1086/432542},
archivePrefix = {arXiv},
       eprint = {astro-ph/0506134},
 primaryClass = {astro-ph},
       adsurl = {https://ui.adsabs.harvard.edu/abs/2005ApJS..160..469F}
}

@ARTICLE{abdo2010,
       author = {{Abdo}, A.~A. and {Ackermann}, M. and {Ajello}, M. and {Allafort}, A. and {Antolini}, E. and {Atwood}, W.~B. and {Axelsson}, M. and {Baldini}, L. and {Ballet}, J. and {Barbiellini}, G. and {Bastieri}, D. and {Baughman}, B.~M. and {Bechtol}, K. and {Bellazzini}, R. and {Belli}, F. and {Berenji}, B. and {Bisello}, D. and {Blandford}, R.~D. and {Bloom}, E.~D. and {Bonamente}, E. and {Bonnell}, J. and {Borgland}, A.~W. and {Bouvier}, A. and {Bregeon}, J. and {Brez}, A. and {Brigida}, M. and {Bruel}, P. and {Burnett}, T.~H. and {Busetto}, G. and {Buson}, S. and {Caliandro}, G.~A. and {Cameron}, R.~A. and {Campana}, R. and {Canadas}, B. and {Caraveo}, P.~A. and {Carrigan}, S. and {Casandjian}, J.~M. and {Cavazzuti}, E. and {Ceccanti}, M. and {Cecchi}, C. and {{\c{C}}elik}, {\"O}. and {Charles}, E. and {Chekhtman}, A. and {Cheung}, C.~C. and {Chiang}, J. and {Cillis}, A.~N. and {Ciprini}, S. and {Claus}, R. and {Cohen-Tanugi}, J. and {Conrad}, J. and {Corbet}, R. and {Davis}, D.~S. and {DeKlotz}, M. and {den Hartog}, P.~R. and {Dermer}, C.~D. and {de Angelis}, A. and {de Luca}, A. and {de Palma}, F. and {Digel}, S.~W. and {Dormody}, M. and {Silva}, E. do Couto e. and {Drell}, P.~S. and {Dubois}, R. and {Dumora}, D. and {Fabiani}, D. and {Farnier}, C. and {Favuzzi}, C. and {Fegan}, S.~J. and {Ferrara}, E.~C. and {Focke}, W.~B. and {Fortin}, P. and {Frailis}, M. and {Fukazawa}, Y. and {Funk}, S. and {Fusco}, P. and {Gargano}, F. and {Gasparrini}, D. and {Gehrels}, N. and {Germani}, S. and {Giavitto}, G. and {Giebels}, B. and {Giglietto}, N. and {Giommi}, P. and {Giordano}, F. and {Giroletti}, M. and {Glanzman}, T. and {Godfrey}, G. and {Grenier}, I.~A. and {Grondin}, M. -H. and {Grove}, J.~E. and {Guillemot}, L. and {Guiriec}, S. and {Gustafsson}, M. and {Hadasch}, D. and {Hanabata}, Y. and {Harding}, A.~K. and {Hayashida}, M. and {Hays}, E. and {Healey}, S.~E. and {Hill}, A.~B. and {Horan}, D. and {Hughes}, R.~E. and {Iafrate}, G. and {J{\'o}hannesson}, G. and {Johnson}, A.~S. and {Johnson}, R.~P. and {Johnson}, T.~J. and {Johnson}, W.~N. and {Kamae}, T. and {Katagiri}, H. and {Kataoka}, J. and {Kawai}, N. and {Kerr}, M. and {Kn{\"o}dlseder}, J. and {Kocevski}, D. and {Kuss}, M. and {Lande}, J. and {Landriu}, D. and {Latronico}, L. and {Lee}, S. -H. and {Lemoine-Goumard}, M. and {Lionetto}, A.~M. and {Llena Garde}, M. and {Longo}, F. and {Loparco}, F. and {Lott}, B. and {Lovellette}, M.~N. and {Lubrano}, P. and {Madejski}, G.~M. and {Makeev}, A. and {Marangelli}, B. and {Marelli}, M. and {Massaro}, E. and {Mazziotta}, M.~N. and {McConville}, W. and {McEnery}, J.~E. and {Michelson}, P.~F. and {Minuti}, M. and {Mitthumsiri}, W. and {Mizuno}, T. and {Moiseev}, A.~A. and {Mongelli}, M. and {Monte}, C. and {Monzani}, M.~E. and {Moretti}, E. and {Morselli}, A. and {Moskalenko}, I.~V. and {Murgia}, S. and {Nakajima}, H. and {Nakamori}, T. and {Naumann-Godo}, M. and {Nolan}, P.~L. and {Norris}, J.~P. and {Nuss}, E. and {Ohno}, M. and {Ohsugi}, T. and {Omodei}, N. and {Orlando}, E. and {Ormes}, J.~F. and {Ozaki}, M. and {Paccagnella}, A. and {Paneque}, D. and {Panetta}, J.~H. and {Parent}, D. and {Pelassa}, V. and {Pepe}, M. and {Pesce-Rollins}, M. and {Pinchera}, M. and {Piron}, F. and {Porter}, T.~A. and {Poupard}, L. and {Rain{\`o}}, S. and {Rando}, R. and {Ray}, P.~S. and {Razzano}, M. and {Razzaque}, S. and {Rea}, N. and {Reimer}, A. and {Reimer}, O. and {Reposeur}, T. and {Ripken}, J. and {Ritz}, S. and {Rochester}, L.~S. and {Rodriguez}, A.~Y. and {Romani}, R.~W. and {Roth}, M. and {Sadrozinski}, H.~F. -W. and {Salvetti}, D. and {Sanchez}, D. and {Sander}, A. and {Saz Parkinson}, P.~M. and {Scargle}, J.~D. and {Schalk}, T.~L. and {Scolieri}, G. and {Sgr{\`o}}, C. and {Shaw}, M.~S. and {Siskind}, E.~J. and {Smith}, D.~A. and {Smith}, P.~D. and {Spandre}, G. and {Spinelli}, P. and {Starck}, J. -L. and {Stephens}, T.~E. and {Striani}, E. and {Strickman}, M.~S. and {Strong}, A.~W. and {Suson}, D.~J. and {Tajima}, H. and {Takahashi}, H. and {Takahashi}, T. and {Tanaka}, T. and {Thayer}, J.~B. and {Thayer}, J.~G. and {Thompson}, D.~J. and {Tibaldo}, L. and {Tibolla}, O. and {Tinebra}, F. and {Torres}, D.~F. and {Tosti}, G. and {Tramacere}, A. and {Uchiyama}, Y. and {Usher}, T.~L. and {Van Etten}, A. and {Vasileiou}, V. and {Vilchez}, N. and {Vitale}, V. and {Waite}, A.~P. and {Wallace}, E. and {Wang}, P. and {Watters}, K. and {Winer}, B.~L. and {Wood}, K.~S. and {Yang}, Z. and {Ylinen}, T. and {Ziegler}, M. and {Fermi LAT Collaboration}},
        title = "{Fermi Large Area Telescope First Source Catalog}",
      journal = {\apjs},
         year = 2010,
        month = jun,
       volume = {188},
       number = {2},
        pages = {405-436},
          doi = {10.1088/0067-0049/188/2/405},
archivePrefix = {arXiv},
       eprint = {1002.2280},
 primaryClass = {astro-ph.HE},
       adsurl = {https://ui.adsabs.harvard.edu/abs/2010ApJS..188..405A}
}

@ARTICLE{nolan2012,
       author = {{Nolan}, P.~L. and {Abdo}, A.~A. and {Ackermann}, M. and {Ajello}, M. and {Allafort}, A. and {Antolini}, E. and {Atwood}, W.~B. and {Axelsson}, M. and {Baldini}, L. and {Ballet}, J. and {Barbiellini}, G. and {Bastieri}, D. and {Bechtol}, K. and {Belfiore}, A. and {Bellazzini}, R. and {Berenji}, B. and {Bignami}, G.~F. and {Blandford}, R.~D. and {Bloom}, E.~D. and {Bonamente}, E. and {Bonnell}, J. and {Borgland}, A.~W. and {Bottacini}, E. and {Bouvier}, A. and {Brandt}, T.~J. and {Bregeon}, J. and {Brigida}, M. and {Bruel}, P. and {Buehler}, R. and {Burnett}, T.~H. and {Buson}, S. and {Caliandro}, G.~A. and {Cameron}, R.~A. and {Campana}, R. and {Ca{\~n}adas}, B. and {Cannon}, A. and {Caraveo}, P.~A. and {Casandjian}, J.~M. and {Cavazzuti}, E. and {Ceccanti}, M. and {Cecchi}, C. and {{\c{C}}elik}, {\"O}. and {Charles}, E. and {Chekhtman}, A. and {Cheung}, C.~C. and {Chiang}, J. and {Chipaux}, R. and {Ciprini}, S. and {Claus}, R. and {Cohen-Tanugi}, J. and {Cominsky}, L.~R. and {Conrad}, J. and {Corbet}, R. and {Cutini}, S. and {D'Ammando}, F. and {Davis}, D.~S. and {de Angelis}, A. and {DeCesar}, M.~E. and {DeKlotz}, M. and {De Luca}, A. and {den Hartog}, P.~R. and {de Palma}, F. and {Dermer}, C.~D. and {Digel}, S.~W. and {Silva}, E. do Couto e. and {Drell}, P.~S. and {Drlica-Wagner}, A. and {Dubois}, R. and {Dumora}, D. and {Enoto}, T. and {Escande}, L. and {Fabiani}, D. and {Falletti}, L. and {Favuzzi}, C. and {Fegan}, S.~J. and {Ferrara}, E.~C. and {Focke}, W.~B. and {Fortin}, P. and {Frailis}, M. and {Fukazawa}, Y. and {Funk}, S. and {Fusco}, P. and {Gargano}, F. and {Gasparrini}, D. and {Gehrels}, N. and {Germani}, S. and {Giebels}, B. and {Giglietto}, N. and {Giommi}, P. and {Giordano}, F. and {Giroletti}, M. and {Glanzman}, T. and {Godfrey}, G. and {Grenier}, I.~A. and {Grondin}, M. -H. and {Grove}, J.~E. and {Guillemot}, L. and {Guiriec}, S. and {Gustafsson}, M. and {Hadasch}, D. and {Hanabata}, Y. and {Harding}, A.~K. and {Hayashida}, M. and {Hays}, E. and {Hill}, A.~B. and {Horan}, D. and {Hou}, X. and {Hughes}, R.~E. and {Iafrate}, G. and {Itoh}, R. and {J{\'o}hannesson}, G. and {Johnson}, R.~P. and {Johnson}, T.~E. and {Johnson}, A.~S. and {Johnson}, T.~J. and {Kamae}, T. and {Katagiri}, H. and {Kataoka}, J. and {Katsuta}, J. and {Kawai}, N. and {Kerr}, M. and {Kn{\"o}dlseder}, J. and {Kocevski}, D. and {Kuss}, M. and {Lande}, J. and {Landriu}, D. and {Latronico}, L. and {Lemoine-Goumard}, M. and {Lionetto}, A.~M. and {Llena Garde}, M. and {Longo}, F. and {Loparco}, F. and {Lott}, B. and {Lovellette}, M.~N. and {Lubrano}, P. and {Madejski}, G.~M. and {Marelli}, M. and {Massaro}, E. and {Mazziotta}, M.~N. and {McConville}, W. and {McEnery}, J.~E. and {Mehault}, J. and {Michelson}, P.~F. and {Minuti}, M. and {Mitthumsiri}, W. and {Mizuno}, T. and {Moiseev}, A.~A. and {Mongelli}, M. and {Monte}, C. and {Monzani}, M.~E. and {Morselli}, A. and {Moskalenko}, I.~V. and {Murgia}, S. and {Nakamori}, T. and {Naumann-Godo}, M. and {Norris}, J.~P. and {Nuss}, E. and {Nymark}, T. and {Ohno}, M. and {Ohsugi}, T. and {Okumura}, A. and {Omodei}, N. and {Orlando}, E. and {Ormes}, J.~F. and {Ozaki}, M. and {Paneque}, D. and {Panetta}, J.~H. and {Parent}, D. and {Perkins}, J.~S. and {Pesce-Rollins}, M. and {Pierbattista}, M. and {Pinchera}, M. and {Piron}, F. and {Pivato}, G. and {Porter}, T.~A. and {Racusin}, J.~L. and {Rain{\`o}}, S. and {Rando}, R. and {Razzano}, M. and {Razzaque}, S. and {Reimer}, A. and {Reimer}, O. and {Reposeur}, T. and {Ritz}, S. and {Rochester}, L.~S. and {Romani}, R.~W. and {Roth}, M. and {Rousseau}, R. and {Ryde}, F. and {Sadrozinski}, H.~F. -W. and {Salvetti}, D. and {Sanchez}, D.~A. and {Saz Parkinson}, P.~M. and {Sbarra}, C. and {Scargle}, J.~D. and {Schalk}, T.~L. and {Sgr{\`o}}, C. and {Shaw}, M.~S. and {Shrader}, C. and {Siskind}, E.~J. and {Smith}, D.~A. and {Spandre}, G. and {Spinelli}, P. and {Stephens}, T.~E. and {Strickman}, M.~S. and {Suson}, D.~J. and {Tajima}, H. and {Takahashi}, H. and {Takahashi}, T. and {Tanaka}, T. and {Thayer}, J.~G. and {Thayer}, J.~B. and {Thompson}, D.~J. and {Tibaldo}, L. and {Tibolla}, O. and {Tinebra}, F. and {Tinivella}, M. and {Torres}, D.~F. and {Tosti}, G. and {Troja}, E. and {Uchiyama}, Y. and {Vandenbroucke}, J. and {Van Etten}, A. and {Van Klaveren}, B. and {Vasileiou}, V. and {Vianello}, G. and {Vitale}, V. and {Waite}, A.~P. and {Wallace}, E. and {Wang}, P. and {Werner}, M. and {Winer}, B.~L. and {Wood}, D.~L. and {Wood}, K.~S. and {Wood}, M. and {Yang}, Z. and {Zimmer}, S.},
        title = "{Fermi Large Area Telescope Second Source Catalog}",
      journal = {\apjs},
         year = 2012,
        month = apr,
       volume = {199},
       number = {2},
          eid = {31},
        pages = {31},
          doi = {10.1088/0067-0049/199/2/31},
archivePrefix = {arXiv},
       eprint = {1108.1435},
 primaryClass = {astro-ph.HE},
       adsurl = {https://ui.adsabs.harvard.edu/abs/2012ApJS..199...31N}
}

@ARTICLE{acero2015,
       author = {{Acero}, F. and {Ackermann}, M. and {Ajello}, M. and {Albert}, A. and {Atwood}, W.~B. and {Axelsson}, M. and {Baldini}, L. and {Ballet}, J. and {Barbiellini}, G. and {Bastieri}, D. and {Belfiore}, A. and {Bellazzini}, R. and {Bissaldi}, E. and {Blandford}, R.~D. and {Bloom}, E.~D. and {Bogart}, J.~R. and {Bonino}, R. and {Bottacini}, E. and {Bregeon}, J. and {Britto}, R.~J. and {Bruel}, P. and {Buehler}, R. and {Burnett}, T.~H. and {Buson}, S. and {Caliandro}, G.~A. and {Cameron}, R.~A. and {Caputo}, R. and {Caragiulo}, M. and {Caraveo}, P.~A. and {Casandjian}, J.~M. and {Cavazzuti}, E. and {Charles}, E. and {Chaves}, R.~C.~G. and {Chekhtman}, A. and {Cheung}, C.~C. and {Chiang}, J. and {Chiaro}, G. and {Ciprini}, S. and {Claus}, R. and {Cohen-Tanugi}, J. and {Cominsky}, L.~R. and {Conrad}, J. and {Cutini}, S. and {D'Ammando}, F. and {de Angelis}, A. and {DeKlotz}, M. and {de Palma}, F. and {Desiante}, R. and {Digel}, S.~W. and {Di Venere}, L. and {Drell}, P.~S. and {Dubois}, R. and {Dumora}, D. and {Favuzzi}, C. and {Fegan}, S.~J. and {Ferrara}, E.~C. and {Finke}, J. and {Franckowiak}, A. and {Fukazawa}, Y. and {Funk}, S. and {Fusco}, P. and {Gargano}, F. and {Gasparrini}, D. and {Giebels}, B. and {Giglietto}, N. and {Giommi}, P. and {Giordano}, F. and {Giroletti}, M. and {Glanzman}, T. and {Godfrey}, G. and {Grenier}, I.~A. and {Grondin}, M. -H. and {Grove}, J.~E. and {Guillemot}, L. and {Guiriec}, S. and {Hadasch}, D. and {Harding}, A.~K. and {Hays}, E. and {Hewitt}, J.~W. and {Hill}, A.~B. and {Horan}, D. and {Iafrate}, G. and {Jogler}, T. and {J{\'o}hannesson}, G. and {Johnson}, R.~P. and {Johnson}, A.~S. and {Johnson}, T.~J. and {Johnson}, W.~N. and {Kamae}, T. and {Kataoka}, J. and {Katsuta}, J. and {Kuss}, M. and {La Mura}, G. and {Landriu}, D. and {Larsson}, S. and {Latronico}, L. and {Lemoine-Goumard}, M. and {Li}, J. and {Li}, L. and {Longo}, F. and {Loparco}, F. and {Lott}, B. and {Lovellette}, M.~N. and {Lubrano}, P. and {Madejski}, G.~M. and {Massaro}, F. and {Mayer}, M. and {Mazziotta}, M.~N. and {McEnery}, J.~E. and {Michelson}, P.~F. and {Mirabal}, N. and {Mizuno}, T. and {Moiseev}, A.~A. and {Mongelli}, M. and {Monzani}, M.~E. and {Morselli}, A. and {Moskalenko}, I.~V. and {Murgia}, S. and {Nuss}, E. and {Ohno}, M. and {Ohsugi}, T. and {Omodei}, N. and {Orienti}, M. and {Orlando}, E. and {Ormes}, J.~F. and {Paneque}, D. and {Panetta}, J.~H. and {Perkins}, J.~S. and {Pesce-Rollins}, M. and {Piron}, F. and {Pivato}, G. and {Porter}, T.~A. and {Racusin}, J.~L. and {Rando}, R. and {Razzano}, M. and {Razzaque}, S. and {Reimer}, A. and {Reimer}, O. and {Reposeur}, T. and {Rochester}, L.~S. and {Romani}, R.~W. and {Salvetti}, D. and {S{\'a}nchez-Conde}, M. and {Saz Parkinson}, P.~M. and {Schulz}, A. and {Siskind}, E.~J. and {Smith}, D.~A. and {Spada}, F. and {Spandre}, G. and {Spinelli}, P. and {Stephens}, T.~E. and {Strong}, A.~W. and {Suson}, D.~J. and {Takahashi}, H. and {Takahashi}, T. and {Tanaka}, Y. and {Thayer}, J.~G. and {Thayer}, J.~B. and {Thompson}, D.~J. and {Tibaldo}, L. and {Tibolla}, O. and {Torres}, D.~F. and {Torresi}, E. and {Tosti}, G. and {Troja}, E. and {Van Klaveren}, B. and {Vianello}, G. and {Winer}, B.~L. and {Wood}, K.~S. and {Wood}, M. and {Zimmer}, S. and {Fermi-LAT Collaboration}},
        title = "{Fermi Large Area Telescope Third Source Catalog}",
      journal = {\apjs},
         year = 2015,
        month = jun,
       volume = {218},
       number = {2},
          eid = {23},
        pages = {23},
          doi = {10.1088/0067-0049/218/2/23},
archivePrefix = {arXiv},
       eprint = {1501.02003},
 primaryClass = {astro-ph.HE},
       adsurl = {https://ui.adsabs.harvard.edu/abs/2015ApJS..218...23A}
}

@ARTICLE{atwood2009,
       author = {{Atwood}, W.~B. and {Abdo}, A.~A. and {Ackermann}, M. and {Althouse}, W. and {Anderson}, B. and {Axelsson}, M. and {Baldini}, L. and {Ballet}, J. and {Band}, D.~L. and {Barbiellini}, G. and {Bartelt}, J. and {Bastieri}, D. and {Baughman}, B.~M. and {Bechtol}, K. and {B{\'e}d{\'e}r{\`e}de}, D. and {Bellardi}, F. and {Bellazzini}, R. and {Berenji}, B. and {Bignami}, G.~F. and {Bisello}, D. and {Bissaldi}, E. and {Blandford}, R.~D. and {Bloom}, E.~D. and {Bogart}, J.~R. and {Bonamente}, E. and {Bonnell}, J. and {Borgland}, A.~W. and {Bouvier}, A. and {Bregeon}, J. and {Brez}, A. and {Brigida}, M. and {Bruel}, P. and {Burnett}, T.~H. and {Busetto}, G. and {Caliandro}, G.~A. and {Cameron}, R.~A. and {Caraveo}, P.~A. and {Carius}, S. and {Carlson}, P. and {Casandjian}, J.~M. and {Cavazzuti}, E. and {Ceccanti}, M. and {Cecchi}, C. and {Charles}, E. and {Chekhtman}, A. and {Cheung}, C.~C. and {Chiang}, J. and {Chipaux}, R. and {Cillis}, A.~N. and {Ciprini}, S. and {Claus}, R. and {Cohen-Tanugi}, J. and {Condamoor}, S. and {Conrad}, J. and {Corbet}, R. and {Corucci}, L. and {Costamante}, L. and {Cutini}, S. and {Davis}, D.~S. and {Decotigny}, D. and {DeKlotz}, M. and {Dermer}, C.~D. and {de Angelis}, A. and {Digel}, S.~W. and {do Couto e Silva}, E. and {Drell}, P.~S. and {Dubois}, R. and {Dumora}, D. and {Edmonds}, Y. and {Fabiani}, D. and {Farnier}, C. and {Favuzzi}, C. and {Flath}, D.~L. and {Fleury}, P. and {Focke}, W.~B. and {Funk}, S. and {Fusco}, P. and {Gargano}, F. and {Gasparrini}, D. and {Gehrels}, N. and {Gentit}, F. -X. and {Germani}, S. and {Giebels}, B. and {Giglietto}, N. and {Giommi}, P. and {Giordano}, F. and {Glanzman}, T. and {Godfrey}, G. and {Grenier}, I.~A. and {Grondin}, M. -H. and {Grove}, J.~E. and {Guillemot}, L. and {Guiriec}, S. and {Haller}, G. and {Harding}, A.~K. and {Hart}, P.~A. and {Hays}, E. and {Healey}, S.~E. and {Hirayama}, M. and {Hjalmarsdotter}, L. and {Horn}, R. and {Hughes}, R.~E. and {J{\'o}hannesson}, G. and {Johansson}, G. and {Johnson}, A.~S. and {Johnson}, R.~P. and {Johnson}, T.~J. and {Johnson}, W.~N. and {Kamae}, T. and {Katagiri}, H. and {Kataoka}, J. and {Kavelaars}, A. and {Kawai}, N. and {Kelly}, H. and {Kerr}, M. and {Klamra}, W. and {Kn{\"o}dlseder}, J. and {Kocian}, M.~L. and {Komin}, N. and {Kuehn}, F. and {Kuss}, M. and {Landriu}, D. and {Latronico}, L. and {Lee}, B. and {Lee}, S. -H. and {Lemoine-Goumard}, M. and {Lionetto}, A.~M. and {Longo}, F. and {Loparco}, F. and {Lott}, B. and {Lovellette}, M.~N. and {Lubrano}, P. and {Madejski}, G.~M. and {Makeev}, A. and {Marangelli}, B. and {Massai}, M.~M. and {Mazziotta}, M.~N. and {McEnery}, J.~E. and {Menon}, N. and {Meurer}, C. and {Michelson}, P.~F. and {Minuti}, M. and {Mirizzi}, N. and {Mitthumsiri}, W. and {Mizuno}, T. and {Moiseev}, A.~A. and {Monte}, C. and {Monzani}, M.~E. and {Moretti}, E. and {Morselli}, A. and {Moskalenko}, I.~V. and {Murgia}, S. and {Nakamori}, T. and {Nishino}, S. and {Nolan}, P.~L. and {Norris}, J.~P. and {Nuss}, E. and {Ohno}, M. and {Ohsugi}, T. and {Omodei}, N. and {Orlando}, E. and {Ormes}, J.~F. and {Paccagnella}, A. and {Paneque}, D. and {Panetta}, J.~H. and {Parent}, D. and {Pearce}, M. and {Pepe}, M. and {Perazzo}, A. and {Pesce-Rollins}, M. and {Picozza}, P. and {Pieri}, L. and {Pinchera}, M. and {Piron}, F. and {Porter}, T.~A. and {Poupard}, L. and {Rain{\`o}}, S. and {Rando}, R. and {Rapposelli}, E. and {Razzano}, M. and {Reimer}, A. and {Reimer}, O. and {Reposeur}, T. and {Reyes}, L.~C. and {Ritz}, S. and {Rochester}, L.~S. and {Rodriguez}, A.~Y. and {Romani}, R.~W. and {Roth}, M. and {Russell}, J.~J. and {Ryde}, F. and {Sabatini}, S. and {Sadrozinski}, H.~F. -W. and {Sanchez}, D. and {Sander}, A. and {Sapozhnikov}, L. and {Parkinson}, P.~M. Saz and {Scargle}, J.~D. and {Schalk}, T.~L. and {Scolieri}, G. and {Sgr{\`o}}, C. and {Share}, G.~H. and {Shaw}, M. and {Shimokawabe}, T. and {Shrader}, C. and {Sierpowska-Bartosik}, A. and {Siskind}, E.~J. and {Smith}, D.~A. and {Smith}, P.~D. and {Spandre}, G. and {Spinelli}, P. and {Starck}, J. -L. and {Stephens}, T.~E. and {Strickman}, M.~S. and {Strong}, A.~W. and {Suson}, D.~J. and {Tajima}, H. and {Takahashi}, H. and {Takahashi}, T. and {Tanaka}, T. and {Tenze}, A. and {Tether}, S. and {Thayer}, J.~B. and {Thayer}, J.~G. and {Thompson}, D.~J. and {Tibaldo}, L. and {Tibolla}, O. and {Torres}, D.~F. and {Tosti}, G. and {Tramacere}, A. and {Turri}, M. and {Usher}, T.~L. and {Vilchez}, N. and {Vitale}, V. and {Wang}, P. and {Watters}, K. and {Winer}, B.~L. and {Wood}, K.~S. and {Ylinen}, T. and {Ziegler}, M.},
        title = "{The Large Area Telescope on the Fermi Gamma-Ray Space Telescope Mission}",
      journal = {\apj},
         year = 2009,
        month = jun,
       volume = {697},
       number = {2},
        pages = {1071-1102},
          doi = {10.1088/0004-637X/697/2/1071},
archivePrefix = {arXiv},
       eprint = {0902.1089},
 primaryClass = {astro-ph.IM},
       adsurl = {https://ui.adsabs.harvard.edu/abs/2009ApJ...697.1071A}
}

@article{abdollahi2022,
	doi = {10.3847/1538-4365/ac6751},
  	url = {https://doi.org/10.3847\%2F1538-4365\%2Fac6751},
  	year = 2022,
	month = {jun},
  	publisher = {American Astronomical Society},
  	volume = {260},
  	number = {2},
  	pages = {53},
  	author = {S. Abdollahi and F. Acero and L. Baldini and J. Ballet and D. Bastieri and R. Bellazzini and B. Berenji and A. Berretta and E. Bissaldi and R. D. Blandford and E. Bloom and R. Bonino and A. Brill and R. J. Britto and P. Bruel and T. H. Burnett and S. Buson and R. A. Cameron and R. Caputo and P. A. Caraveo and D. Castro and S. Chaty and C. C. Cheung and G. Chiaro and N. Cibrario and S. Ciprini and J. Coronado-Bl{\'{a}
}zquez and M. Crnogorcevic and S. Cutini and F. D'Ammando and S. De Gaetano and S. W. Digel and N. Di Lalla and F. Dirirsa and L. Di Venere and A. Dom{\'{\i}}nguez and V. Fallah Ramazani and S. J. Fegan and E. C. Ferrara and A. Fiori and H. Fleischhack and A. Franckowiak and Y. Fukazawa and S. Funk and P. Fusco and G. Galanti and V. Gammaldi and F. Gargano and S. Garrappa and D. Gasparrini and F. Giacchino and N. Giglietto and F. Giordano and M. Giroletti and T. Glanzman and D. Green and I. A. Grenier and M.-H. Grondin and L. Guillemot and S. Guiriec and M. Gustafsson and A. K. Harding and E. Hays and J. W. Hewitt and D. Horan and X. Hou and G. J{\'{o}}hannesson and C. Karwin and T. Kayanoki and M. Kerr and M. Kuss and D. Landriu and S. Larsson and L. Latronico and M. Lemoine-Goumard and J. Li and I. Liodakis and F. Longo and F. Loparco and B. Lott and P. Lubrano and S. Maldera and D. Malyshev and A. Manfreda and G. Mart{\'{\i}}-Devesa and M. N. Mazziotta and I. Mereu and M. Meyer and P. F. Michelson and N. Mirabal and W. Mitthumsiri and T. Mizuno and A. A. Moiseev and M. E. Monzani and A. Morselli and I. V. Moskalenko and M. Negro and E. Nuss and N. Omodei and M. Orienti and E. Orlando and D. Paneque and Z. Pei and J. S. Perkins and M. Persic and M. Pesce-Rollins and V. Petrosian and R. Pillera and H. Poon and T. A. Porter and G. Principe and S. Rain{\`{o}} and R. Rando and B. Rani and M. Razzano and S. Razzaque and A. Reimer and O. Reimer and T. Reposeur and M. S{\'{a}}nchez-Conde and P. M. Saz Parkinson and L. Scotton and D. Serini and C. Sgr{\`{o}} and E. J. Siskind and D. A. Smith and G. Spandre and P. Spinelli and K. Sueoka and D. J. Suson and H. Tajima and D. Tak and J. B. Thayer and D. J. Thompson and D. F. Torres and E. Troja and J. Valverde and K. Wood and G. Zaharijas},
  	title = {Incremental Fermi Large Area Telescope Fourth Source Catalog},
  	journal = {The Astrophysical Journal Supplement Series}
}

@ARTICLE{delvalle2011,
       author = {{del Valle}, Mar{\'\i}a Victoria and {Romero}, Gustavo E. and {Luque-Escamilla}, Pedro Luis and {Mart{\'\i}}, Josep and {Ram{\'o}n S{\'a}nchez-Sutil}, Juan},
        title = "{Are T Tauri Stars Gamma-Ray Emitters?}",
      journal = {\apj},
         year = 2011,
        month = sep,
       volume = {738},
       number = {1},
          eid = {115},
        pages = {115},
          doi = {10.1088/0004-637X/738/1/115},
archivePrefix = {arXiv},
       eprint = {1107.0645},
 primaryClass = {astro-ph.HE},
       adsurl = {https://ui.adsabs.harvard.edu/abs/2011ApJ...738..115D}
}

@ARTICLE{ballet2020,
       author = {{Ballet}, J. and {Burnett}, T.~H. and {Digel}, S.~W. and {Lott}, B.},
        title = "{Fermi Large Area Telescope Fourth Source Catalog Data Release 2}",
      journal = {arXiv e-prints},
         year = 2020,
        month = may,
          eid = {arXiv:2005.11208},
        pages = {arXiv:2005.11208},
          doi = {10.48550/arXiv.2005.11208},
archivePrefix = {arXiv},
       eprint = {2005.11208},
 primaryClass = {astro-ph.HE},
       adsurl = {https://ui.adsabs.harvard.edu/abs/2020arXiv200511208B}
}

@ARTICLE{abdollahi2020,
       author = {{Abdollahi}, S. and {Acero}, F. and {Ackermann}, M. and {Ajello}, M. and {Atwood}, W.~B. and {Axelsson}, M. and {Baldini}, L. and {Ballet}, J. and {Barbiellini}, G. and {Bastieri}, D. and {Becerra Gonzalez}, J. and {Bellazzini}, R. and {Berretta}, A. and {Bissaldi}, E. and {Blandford}, R.~D. and {Bloom}, E.~D. and {Bonino}, R. and {Bottacini}, E. and {Brandt}, T.~J. and {Bregeon}, J. and {Bruel}, P. and {Buehler}, R. and {Burnett}, T.~H. and {Buson}, S. and {Cameron}, R.~A. and {Caputo}, R. and {Caraveo}, P.~A. and {Casandjian}, J.~M. and {Castro}, D. and {Cavazzuti}, E. and {Charles}, E. and {Chaty}, S. and {Chen}, S. and {Cheung}, C.~C. and {Chiaro}, G. and {Ciprini}, S. and {Cohen-Tanugi}, J. and {Cominsky}, L.~R. and {Coronado-Bl{\'a}zquez}, J. and {Costantin}, D. and {Cuoco}, A. and {Cutini}, S. and {D'Ammando}, F. and {DeKlotz}, M. and {de la Torre Luque}, P. and {de Palma}, F. and {Desai}, A. and {Digel}, S.~W. and {Di Lalla}, N. and {Di Mauro}, M. and {Di Venere}, L. and {Dom{\'\i}nguez}, A. and {Dumora}, D. and {Fana Dirirsa}, F. and {Fegan}, S.~J. and {Ferrara}, E.~C. and {Franckowiak}, A. and {Fukazawa}, Y. and {Funk}, S. and {Fusco}, P. and {Gargano}, F. and {Gasparrini}, D. and {Giglietto}, N. and {Giommi}, P. and {Giordano}, F. and {Giroletti}, M. and {Glanzman}, T. and {Green}, D. and {Grenier}, I.~A. and {Griffin}, S. and {Grondin}, M. -H. and {Grove}, J.~E. and {Guiriec}, S. and {Harding}, A.~K. and {Hayashi}, K. and {Hays}, E. and {Hewitt}, J.~W. and {Horan}, D. and {J{\'o}hannesson}, G. and {Johnson}, T.~J. and {Kamae}, T. and {Kerr}, M. and {Kocevski}, D. and {Kovac'evic'}, M. and {Kuss}, M. and {Landriu}, D. and {Larsson}, S. and {Latronico}, L. and {Lemoine-Goumard}, M. and {Li}, J. and {Liodakis}, I. and {Longo}, F. and {Loparco}, F. and {Lott}, B. and {Lovellette}, M.~N. and {Lubrano}, P. and {Madejski}, G.~M. and {Maldera}, S. and {Malyshev}, D. and {Manfreda}, A. and {Marchesini}, E.~J. and {Marcotulli}, L. and {Mart{\'\i}-Devesa}, G. and {Martin}, P. and {Massaro}, F. and {Mazziotta}, M.~N. and {McEnery}, J.~E. and {Mereu}, I. and {Meyer}, M. and {Michelson}, P.~F. and {Mirabal}, N. and {Mizuno}, T. and {Monzani}, M.~E. and {Morselli}, A. and {Moskalenko}, I.~V. and {Negro}, M. and {Nuss}, E. and {Ojha}, R. and {Omodei}, N. and {Orienti}, M. and {Orlando}, E. and {Ormes}, J.~F. and {Palatiello}, M. and {Paliya}, V.~S. and {Paneque}, D. and {Pei}, Z. and {Pe{\~n}a-Herazo}, H. and {Perkins}, J.~S. and {Persic}, M. and {Pesce-Rollins}, M. and {Petrosian}, V. and {Petrov}, L. and {Piron}, F. and {Poon}, H. and {Porter}, T.~A. and {Principe}, G. and {Rain{\`o}}, S. and {Rando}, R. and {Razzano}, M. and {Razzaque}, S. and {Reimer}, A. and {Reimer}, O. and {Remy}, Q. and {Reposeur}, T. and {Romani}, R.~W. and {Saz Parkinson}, P.~M. and {Schinzel}, F.~K. and {Serini}, D. and {Sgr{\`o}}, C. and {Siskind}, E.~J. and {Smith}, D.~A. and {Spandre}, G. and {Spinelli}, P. and {Strong}, A.~W. and {Suson}, D.~J. and {Tajima}, H. and {Takahashi}, M.~N. and {Tak}, D. and {Thayer}, J.~B. and {Thompson}, D.~J. and {Tibaldo}, L. and {Torres}, D.~F. and {Torresi}, E. and {Valverde}, J. and {Van Klaveren}, B. and {van Zyl}, P. and {Wood}, K. and {Yassine}, M. and {Zaharijas}, G.},
        title = "{Fermi Large Area Telescope Fourth Source Catalog}",
      journal = {\apjs},
         year = 2020,
        month = mar,
       volume = {247},
       number = {1},
          eid = {33},
        pages = {33},
          doi = {10.3847/1538-4365/ab6bcb},
archivePrefix = {arXiv},
       eprint = {1902.10045},
 primaryClass = {astro-ph.HE},
       adsurl = {https://ui.adsabs.harvard.edu/abs/2020ApJS..247...33A}
}

@ARTICLE{getman2008a,
       author = {{Getman}, Konstantin V. and {Feigelson}, Eric D. and {Broos}, Patrick S. and {Micela}, Giuseppina and {Garmire}, Gordon P.},
        title = "{X-Ray Flares in Orion Young Stars. I. Flare Characteristics}",
      journal = {\apj},
         year = 2008,
        month = nov,
       volume = {688},
       number = {1},
        pages = {418-436},
          doi = {10.1086/592033},
archivePrefix = {arXiv},
       eprint = {0807.3005},
 primaryClass = {astro-ph},
       adsurl = {https://ui.adsabs.harvard.edu/abs/2008ApJ...688..418G}
}

@ARTICLE{getman2008b,
       author = {{Getman}, Konstantin V. and {Feigelson}, Eric D. and {Micela}, Giusi and {Jardine}, Moira M. and {Gregory}, Scott G. and {Garmire}, Gordon P.},
        title = "{X-Ray Flares in Orion Young Stars. II. Flares, Magnetospheres, and Protoplanetary Disks}",
      journal = {\apj},
         year = 2008,
        month = nov,
       volume = {688},
       number = {1},
        pages = {437-455},
          doi = {10.1086/592034},
archivePrefix = {arXiv},
       eprint = {0807.3007},
 primaryClass = {astro-ph},
       adsurl = {https://ui.adsabs.harvard.edu/abs/2008ApJ...688..437G}
}

@ARTICLE{feigelson1981,
       author = {{Feigelson}, E.~D. and {Decampli}, W.~M.},
        title = "{Observations of X-ray emission from T Tau stars.}",
      journal = {\apjl},
         year = 1981,
        month = jan,
       volume = {243},
        pages = {L89-L93},
          doi = {10.1086/183449},
       adsurl = {https://ui.adsabs.harvard.edu/abs/1981ApJ...243L..89F}
}

@ARTICLE{montmerle1983,
       author = {{Montmerle}, T. and {Koch-Miramond}, L. and {Falgarone}, E. and {Grindlay}, J.~E.},
        title = "{Einstein observations of the Rho Ophiuchi dark cloud : an X-ray christmas tree.}",
      journal = {\apj},
         year = 1983,
        month = jun,
       volume = {269},
        pages = {182-201},
          doi = {10.1086/161029},
       adsurl = {https://ui.adsabs.harvard.edu/abs/1983ApJ...269..182M}
}

@ARTICLE{getman2005,
       author = {{Getman}, K.~V. and {Flaccomio}, E. and {Broos}, P.~S. and {Grosso}, N. and {Tsujimoto}, M. and {Townsley}, L. and {Garmire}, G.~P. and {Kastner}, J. and {Li}, J. and {Harnden}, F.~R., Jr. and {Wolk}, S. and {Murray}, S.~S. and {Lada}, C.~J. and {Muench}, A.~A. and {McCaughrean}, M.~J. and {Meeus}, G. and {Damiani}, F. and {Micela}, G. and {Sciortino}, S. and {Bally}, J. and {Hillenbrand}, L.~A. and {Herbst}, W. and {Preibisch}, T. and {Feigelson}, E.~D.},
        title = "{Chandra Orion Ultradeep Project: Observations and Source Lists}",
      journal = {\apjs},
         year = 2005,
        month = oct,
       volume = {160},
       number = {2},
        pages = {319-352},
          doi = {10.1086/432092},
archivePrefix = {arXiv},
       eprint = {astro-ph/0410136},
 primaryClass = {astro-ph},
       adsurl = {https://ui.adsabs.harvard.edu/abs/2005ApJS..160..319G}
}

@ARTICLE{gudel2007,
       author = {{G{\"u}del}, Manuel},
        title = "{The Sun in Time: Activity and Environment}",
      journal = {Living Reviews in Solar Physics},
         year = 2007,
        month = dec,
       volume = {4},
       number = {1},
          eid = {3},
        pages = {3},
          doi = {10.12942/lrsp-2007-3},
archivePrefix = {arXiv},
       eprint = {0712.1763},
 primaryClass = {astro-ph},
       adsurl = {https://ui.adsabs.harvard.edu/abs/2007LRSP....4....3G}
}

@ARTICLE{filocomo2023,
       author = {{Fil{\'o}como}, A. and {Albacete-Colombo}, J.~F. and {Mestre}, E. and {Pellizza}, L.~J. and {Combi}, J.~A.},
        title = "{{\ensuremath{\gamma}}-ray detection from occasional flares in T Tauri stars of NGC 2071 - I. Observational connection}",
      journal = {\mnras},
         year = 2023,
        month = oct,
       volume = {525},
       number = {2},
        pages = {1726-1730},
          doi = {10.1093/mnras/stad2029},
archivePrefix = {arXiv},
       eprint = {2308.12142},
 primaryClass = {astro-ph.HE},
       adsurl = {https://ui.adsabs.harvard.edu/abs/2023MNRAS.525.1726F}
}

@ARTICLE{sokal2020,
       author = {{Sokal}, Kimberly R. and {Johns-Krull}, Christopher M. and {Mace}, Gregory N. and {Nofi}, Larissa and {Prato}, L. and {Lee}, Jae-Joon and {Jaffe}, Daniel T.},
        title = "{The Mean Magnetic Field Strength of CI Tau}",
      journal = {\apj},
         year = 2020,
        month = jan,
       volume = {888},
       number = {2},
          eid = {116},
        pages = {116},
          doi = {10.3847/1538-4357/ab59d8},
archivePrefix = {arXiv},
       eprint = {1911.00784},
 primaryClass = {astro-ph.SR},
       adsurl = {https://ui.adsabs.harvard.edu/abs/2020ApJ...888..116S}
}

@ARTICLE{escobar2021,
       author = {{Escobar}, G.~J. and {Pellizza}, L.~J. and {Romero}, G.~E.},
        title = "{Cosmic-ray production from neutron escape in microquasar jets}",
      journal = {\aap},
         year = 2021,
        month = jun,
       volume = {650},
          eid = {A136},
        pages = {A136},
          doi = {10.1051/0004-6361/202039860},
archivePrefix = {arXiv},
       eprint = {2104.11975},
 primaryClass = {astro-ph.HE},
       adsurl = {https://ui.adsabs.harvard.edu/abs/2021A&A...650A.136E}
}

@ARTICLE{aharonian2000,
       author = {{Aharonian}, F.~A. and {Atoyan}, A.~M.},
        title = "{Broad-band diffuse gamma ray emission of the galactic disk}",
      journal = {\aap},
         year = 2000,
        month = oct,
       volume = {362},
        pages = {937-952},
          doi = {10.48550/arXiv.astro-ph/0009009},
archivePrefix = {arXiv},
       eprint = {astro-ph/0009009},
 primaryClass = {astro-ph},
       adsurl = {https://ui.adsabs.harvard.edu/abs/2000A&A...362..937A}
}

@ARTICLE{kafexhiu2014,
       author = {{Kafexhiu}, Ervin and {Aharonian}, Felix and {Taylor}, Andrew M. and {Vila}, Gabriela S.},
        title = "{Parametrization of gamma-ray production cross sections for p p interactions in a broad proton energy range from the kinematic threshold to PeV energies}",
      journal = {\prd},
         year = 2014,
        month = dec,
       volume = {90},
       number = {12},
          eid = {123014},
        pages = {123014},
          doi = {10.1103/PhysRevD.90.123014},
archivePrefix = {arXiv},
       eprint = {1406.7369},
 primaryClass = {astro-ph.HE},
       adsurl = {https://ui.adsabs.harvard.edu/abs/2014PhRvD..90l3014K}
}

@ARTICLE{ballet2023,
       author = {{Ballet}, J. and {Bruel}, P. and {Burnett}, T.~H. and {Lott}, B. and {The Fermi-LAT collaboration}},
        title = "{Fermi Large Area Telescope Fourth Source Catalog Data Release 4 (4FGL-DR4)}",
      journal = {arXiv e-prints},
         year = 2023,
        month = jul,
          eid = {arXiv:2307.12546},
        pages = {arXiv:2307.12546},
          doi = {10.48550/arXiv.2307.12546},
archivePrefix = {arXiv},
       eprint = {2307.12546},
 primaryClass = {astro-ph.HE},
       adsurl = {https://ui.adsabs.harvard.edu/abs/2023arXiv230712546B}
}

@ARTICLE{romero2010,
       author = {{Romero}, Gustavo E.},
        title = "{Gamma-ray emission from star-forming regions .}",
      journal = {\memsai},
         year = 2010,
        month = jan,
       volume = {81},
        pages = {181},
       adsurl = {https://ui.adsabs.harvard.edu/abs/2010MmSAI..81..181R}
}

@ARTICLE{lysenko2020,
       author = {{Lysenko}, A.~L. and {Frederiks}, D.~D. and {Fleishman}, G.~D. and {Aptekar}, R.~L. and {Altyntsev}, A.~T. and {Golenetskii}, S.~V. and {Svinkin}, D.~S. and {Ulanov}, MV and {Tsvetkova}, A.~E. and {Ridnaia}, A.~V.},
        title = "{X-ray and gamma-ray emission from solar flares}",
      journal = {Physics Uspekhi},
         year = 2020,
        month = nov,
       volume = {63},
       number = {8},
        pages = {818-832},
          doi = {10.3367/UFNe.2019.06.038757},
       adsurl = {https://ui.adsabs.harvard.edu/abs/2020PhyU...63..818L}
}

@ARTICLE{ackermann2014,
       author = {{Ackermann}, M. and {Ajello}, M. and {Albert}, A. and {Allafort}, A. and {Baldini}, L. and {Barbiellini}, G. and {Bastieri}, D. and {Bechtol}, K. and {Bellazzini}, R. and {Bissaldi}, E. and {Bonamente}, E. and {Bottacini}, E. and {Bouvier}, A. and {Brandt}, T.~J. and {Bregeon}, J. and {Brigida}, M. and {Bruel}, P. and {Buehler}, R. and {Buson}, S. and {Caliandro}, G.~A. and {Cameron}, R.~A. and {Caraveo}, P.~A. and {Cecchi}, C. and {Charles}, E. and {Chekhtman}, A. and {Chen}, Q. and {Chiang}, J. and {Chiaro}, G. and {Ciprini}, S. and {Claus}, R. and {Cohen-Tanugi}, J. and {Conrad}, J. and {Cutini}, S. and {D'Ammando}, F. and {de Angelis}, A. and {de Palma}, F. and {Dermer}, C.~D. and {Desiante}, R. and {Digel}, S.~W. and {Di Venere}, L. and {Silva}, E. do Couto e. and {Drell}, P.~S. and {Drlica-Wagner}, A. and {Favuzzi}, C. and {Fegan}, S.~J. and {Focke}, W.~B. and {Franckowiak}, A. and {Fukazawa}, Y. and {Funk}, S. and {Fusco}, P. and {Gargano}, F. and {Gasparrini}, D. and {Germani}, S. and {Giglietto}, N. and {Giordano}, F. and {Giroletti}, M. and {Glanzman}, T. and {Godfrey}, G. and {Grenier}, I.~A. and {Grove}, J.~E. and {Guiriec}, S. and {Hadasch}, D. and {Hayashida}, M. and {Hays}, E. and {Horan}, D. and {Hughes}, R.~E. and {Inoue}, Y. and {Jackson}, M.~S. and {Jogler}, T. and {J{\'o}hannesson}, G. and {Johnson}, W.~N. and {Kamae}, T. and {Kawano}, T. and {Kn{\"o}dlseder}, J. and {Kuss}, M. and {Lande}, J. and {Larsson}, S. and {Latronico}, L. and {Lemoine-Goumard}, M. and {Longo}, F. and {Loparco}, F. and {Lott}, B. and {Lovellette}, M.~N. and {Lubrano}, P. and {Mayer}, M. and {Mazziotta}, M.~N. and {McEnery}, J.~E. and {Michelson}, P.~F. and {Mizuno}, T. and {Moiseev}, A.~A. and {Monte}, C. and {Monzani}, M.~E. and {Moretti}, E. and {Morselli}, A. and {Moskalenko}, I.~V. and {Murgia}, S. and {Murphy}, R. and {Nemmen}, R. and {Nuss}, E. and {Ohno}, M. and {Ohsugi}, T. and {Okumura}, A. and {Omodei}, N. and {Orienti}, M. and {Orlando}, E. and {Ormes}, J.~F. and {Paneque}, D. and {Panetta}, J.~H. and {Perkins}, J.~S. and {Pesce-Rollins}, M. and {Petrosian}, V. and {Piron}, F. and {Pivato}, G. and {Porter}, T.~A. and {Rain{\`o}}, S. and {Rando}, R. and {Razzano}, M. and {Reimer}, A. and {Reimer}, O. and {Ritz}, S. and {Schulz}, A. and {Sgr{\`o}}, C. and {Siskind}, E.~J. and {Spandre}, G. and {Spinelli}, P. and {Takahashi}, H. and {Takeuchi}, Y. and {Tanaka}, Y. and {Thayer}, J.~G. and {Thayer}, J.~B. and {Thompson}, D.~J. and {Tibaldo}, L. and {Tinivella}, M. and {Tosti}, G. and {Troja}, E. and {Tronconi}, V. and {Usher}, T.~L. and {Vandenbroucke}, J. and {Vasileiou}, V. and {Vianello}, G. and {Vitale}, V. and {Werner}, M. and {Winer}, B.~L. and {Wood}, D.~L. and {Wood}, K.~S. and {Wood}, M. and {Yang}, Z. and {Fermi LAT Collaboration}},
        title = "{High-energy Gamma-Ray Emission from Solar Flares: Summary of Fermi Large Area Telescope Detections and Analysis of Two M-class Flares}",
      journal = {\apj},
         year = 2014,
        month = may,
       volume = {787},
       number = {1},
          eid = {15},
        pages = {15},
          doi = {10.1088/0004-637X/787/1/15},
archivePrefix = {arXiv},
       eprint = {1304.3749},
 primaryClass = {astro-ph.HE},
       adsurl = {https://ui.adsabs.harvard.edu/abs/2014ApJ...787...15A}
}

@ARTICLE{reale2018,
       author = {{Reale}, Fabio and {Lopez-Santiago}, Javier and {Flaccomio}, Ettore and {Petralia}, Antonino and {Sciortino}, Salvatore},
        title = "{X-Ray Flare Oscillations Track Plasma Sloshing along Star-disk Magnetic Tubes in the Orion Star-forming Region}",
      journal = {\apj},
         year = 2018,
        month = mar,
       volume = {856},
       number = {1},
          eid = {51},
        pages = {51},
          doi = {10.3847/1538-4357/aaaf1f},
archivePrefix = {arXiv},
       eprint = {1802.05093},
 primaryClass = {astro-ph.SR},
       adsurl = {https://ui.adsabs.harvard.edu/abs/2018ApJ...856...51R}
}

@ARTICLE{sturrock1971,
       author = {{Sturrock}, P.~A.},
        title = "{A Model of Pulsars}",
      journal = {\apj},
         year = 1971,
        month = mar,
       volume = {164},
        pages = {529},
          doi = {10.1086/150865},
       adsurl = {https://ui.adsabs.harvard.edu/abs/1971ApJ...164..529S}
}

@ARTICLE{smith2008,
       author = {{Smith}, D.~A. and {Guillemot}, L. and {Camilo}, F. and {Cognard}, I. and {Dumora}, D. and {Espinoza}, C. and {Freire}, P.~C.~C. and {Gotthelf}, E.~V. and {Harding}, A.~K. and {Hobbs}, G.~B. and {Johnston}, S. and {Kaspi}, V.~M. and {Kramer}, M. and {Livingstone}, M.~A. and {Lyne}, A.~G. and {Manchester}, R.~N. and {Marshall}, F.~E. and {McLaughlin}, M.~A. and {Noutsos}, A. and {Ransom}, S.~M. and {Roberts}, M.~S.~E. and {Romani}, R.~W. and {Stappers}, B.~W. and {Theureau}, G. and {Thompson}, D.~J. and {Thorsett}, S.~E. and {Wang}, N. and {Weltevrede}, P.},
        title = "{Pulsar timing for the Fermi gamma-ray space telescope}",
      journal = {\aap},
         year = 2008,
        month = dec,
       volume = {492},
       number = {3},
        pages = {923-931},
          doi = {10.1051/0004-6361:200810285},
archivePrefix = {arXiv},
       eprint = {0810.1637},
 primaryClass = {astro-ph},
       adsurl = {https://ui.adsabs.harvard.edu/abs/2008A&A...492..923S}
}

@ARTICLE{balbo2019,
       author = {{Balbo}, Matteo and {Walter}, Roland},
        title = "{Gamma-rays and positrons from Colliding Wind Binaries}",
      journal = {arXiv e-prints},
         year = 2019,
        month = sep,
          eid = {arXiv:1909.00793},
        pages = {arXiv:1909.00793},
          doi = {10.48550/arXiv.1909.00793},
archivePrefix = {arXiv},
       eprint = {1909.00793},
 primaryClass = {astro-ph.HE},
       adsurl = {https://ui.adsabs.harvard.edu/abs/2019arXiv190900793B}
}

@ARTICLE{pshirkov2016,
       author = {{Pshirkov}, M.~S.},
        title = "{The Fermi-LAT view of the colliding wind binaries}",
      journal = {\mnras},
         year = 2016,
        month = mar,
       volume = {457},
       number = {1},
        pages = {L99-L102},
          doi = {10.1093/mnrasl/slv205},
archivePrefix = {arXiv},
       eprint = {1510.03885},
 primaryClass = {astro-ph.HE},
       adsurl = {https://ui.adsabs.harvard.edu/abs/2016MNRAS.457L..99P}
}

@ARTICLE{gaisser1998,
       author = {{Gaisser}, T.~K. and {Protheroe}, R.~J. and {Stanev}, Todor},
        title = "{Gamma-Ray Production in Supernova Remnants}",
      journal = {\apj},
         year = 1998,
        month = jan,
       volume = {492},
       number = {1},
        pages = {219-227},
          doi = {10.1086/305011},
archivePrefix = {arXiv},
       eprint = {astro-ph/9609044},
 primaryClass = {astro-ph},
       adsurl = {https://ui.adsabs.harvard.edu/abs/1998ApJ...492..219G}
}

@article{divenere2018,
title = {Fermi-LAT highlights on Supernova Remnants},
journal = {Nuclear and Particle Physics Proceedings},
volume = {297-299},
pages = {31-38},
year = {2018},
note = {Cosmic Ray Origin - Beyond the Standard Models},
issn = {2405-6014},
doi = {https://doi.org/10.1016/j.nuclphysbps.2018.07.005},
url = {https://www.sciencedirect.com/science/article/pii/S2405601418300907},
author = {L. {Di Venere} and F. {de Palma}}
}

@ARTICLE{somov1997,
       author = {{Somov}, Boris V. and {Kosugi}, Takeo},
        title = "{Collisionless Reconnection and High-Energy Particle Acceleration in Solar Flares}",
      journal = {\apj},
         year = 1997,
        month = aug,
       volume = {485},
       number = {2},
        pages = {859-868},
          doi = {10.1086/304449},
       adsurl = {https://ui.adsabs.harvard.edu/abs/1997ApJ...485..859S}
}

@ARTICLE{kimura2023,
       author = {{Kimura}, Shigeo S. and {Takasao}, Shinsuke and {Tomida}, Kengo},
        title = "{Modeling Hadronic Gamma-Ray Emissions from Solar Flares and Prospects for Detecting Nonthermal Signatures from Protostars}",
      journal = {\apj},
         year = 2023,
        month = feb,
       volume = {944},
       number = {2},
          eid = {192},
        pages = {192},
          doi = {10.3847/1538-4357/acb649},
archivePrefix = {arXiv},
       eprint = {2211.13891},
 primaryClass = {astro-ph.HE},
       adsurl = {https://ui.adsabs.harvard.edu/abs/2023ApJ...944..192K}
}

@ARTICLE{takasao2019,
       author = {{Takasao}, Shinsuke and {Tomida}, Kengo and {Iwasaki}, Kazunari and {Suzuki}, Takeru K.},
        title = "{Giant Protostellar Flares: Accretion-driven Accumulation and Reconnection-driven Ejection of Magnetic Flux in Protostars}",
      journal = {\apjl},
         year = 2019,
        month = jun,
       volume = {878},
       number = {1},
          eid = {L10},
        pages = {L10},
          doi = {10.3847/2041-8213/ab22bb},
archivePrefix = {arXiv},
       eprint = {1902.02007},
 primaryClass = {astro-ph.SR},
       adsurl = {https://ui.adsabs.harvard.edu/abs/2019ApJ...878L..10T}
}

@ARTICLE{verma2013,
       author = {{Verma}, Mahendra K. and {Karak}, Bidya Binay and {Kumar}, Rohit},
        title = "{Dynamo in protostars}",
      journal = {Pramana},
         year = 2013,
        month = dec,
       volume = {81},
       number = {6},
        pages = {1037-1043},
          doi = {10.1007/s12043-013-0628-y},
archivePrefix = {arXiv},
       eprint = {1304.6808},
 primaryClass = {astro-ph.SR},
       adsurl = {https://ui.adsabs.harvard.edu/abs/2013Prama..81.1037V}
}

@ARTICLE{tayler1987,
       author = {{Tayler}, R.~J.},
        title = "{Magnetic activity in pre-main-sequence stars.}",
      journal = {\mnras},
         year = 1987,
        month = aug,
       volume = {227},
        pages = {553-561},
          doi = {10.1093/mnras/227.3.553},
       adsurl = {https://ui.adsabs.harvard.edu/abs/1987MNRAS.227..553T}
}

@INPROCEEDINGS{emeriau-viard2017,
       author = {{Emeriau-Viard}, Constance and {Brun}, Allan Sacha},
        title = "{Dynamo action and magnetic activity during the pre-main sequence: Influence of rotation and structural changes}",
    booktitle = {Living Around Active Stars},
         year = 2017,
       editor = {{Nandy}, D. and {Valio}, A. and {Petit}, P.},
       series = {IAU Symposium},
       volume = {328},
        month = oct,
        pages = {77-84},
          doi = {10.1017/S174392131700429X},
       adsurl = {https://ui.adsabs.harvard.edu/abs/2017IAUS..328...77E}
}

@ARTICLE{ahmad2025,
       author = {{Ahmad}, A. and {Gonz{\'a}lez}, M. and {Hennebelle}, P. and {Lebreuilly}, U. and {Commer{\c{c}}on}, B.},
        title = "{Birth of magnetized low-mass protostars and circumstellar disks}",
      journal = {\aap},
         year = 2025,
        month = apr,
       volume = {696},
          eid = {A238},
        pages = {A238},
          doi = {10.1051/0004-6361/202553663},
archivePrefix = {arXiv},
       eprint = {2503.08637},
 primaryClass = {astro-ph.SR},
       adsurl = {https://ui.adsabs.harvard.edu/abs/2025A&A...696A.238A}
}

@ARTICLE{treumann2009,
       author = {{Treumann}, R.~A.},
        title = "{Fundamentals of collisionless shocks for astrophysical application, 1. Non-relativistic shocks}",
      journal = {\aapr},
         year = 2009,
        month = dec,
       volume = {17},
       number = {4},
        pages = {409-535},
          doi = {10.1007/s00159-009-0024-2},
       adsurl = {https://ui.adsabs.harvard.edu/abs/2009A&ARv..17..409T}
}

@ARTICLE{vink2014,
       author = {{Vink}, Jacco and {Yamazaki}, Ryo},
        title = "{A Critical Shock Mach Number for Particle Acceleration in the Absence of Pre-existing Cosmic Rays: M=\textbackslashsqrt\{5\}}",
      journal = {\apj},
         year = 2014,
        month = jan,
       volume = {780},
       number = {2},
          eid = {125},
        pages = {125},
          doi = {10.1088/0004-637X/780/2/125},
archivePrefix = {arXiv},
       eprint = {1307.4754},
 primaryClass = {astro-ph.HE},
       adsurl = {https://ui.adsabs.harvard.edu/abs/2014ApJ...780..125V}
}

@ARTICLE{Blandford1987,
       author = {{Blandford}, Roger and {Eichler}, David},
        title = "{Particle acceleration at astrophysical shocks: A theory of cosmic ray origin}",
      journal = {\physrep},
         year = 1987,
        month = oct,
       volume = {154},
       number = {1},
        pages = {1-75},
          doi = {10.1016/0370-1573(87)90134-7},
       adsurl = {https://ui.adsabs.harvard.edu/abs/1987PhR...154....1B}
}

@BOOK{rybicki1979,
       author = {{Rybicki}, George B. and {Lightman}, Alan P.},
        title = "{Radiative processes in astrophysics}",
         year = 1979,
       adsurl = {https://ui.adsabs.harvard.edu/abs/1979rpa..book.....R}
}

@ARTICLE{yarza2020,
       author = {{Yarza}, Ricardo and {Wong}, George N. and {Ryan}, Benjamin R. and {Gammie}, Charles F.},
        title = "{Bremsstrahlung in GRMHD Models of Accreting Black Holes}",
      journal = {\apj},
         year = 2020,
        month = jul,
       volume = {898},
       number = {1},
          eid = {50},
        pages = {50},
          doi = {10.3847/1538-4357/ab9808},
archivePrefix = {arXiv},
       eprint = {2006.01145},
 primaryClass = {astro-ph.HE},
       adsurl = {https://ui.adsabs.harvard.edu/abs/2020ApJ...898...50Y}
}

@ARTICLE{finke2008,
       author = {{Finke}, Justin D. and {Dermer}, Charles D. and {B{\"o}ttcher}, Markus},
        title = "{Synchrotron Self-Compton Analysis of TeV X-Ray-Selected BL Lacertae Objects}",
      journal = {\apj},
         year = 2008,
        month = oct,
       volume = {686},
       number = {1},
        pages = {181-194},
          doi = {10.1086/590900},
archivePrefix = {arXiv},
       eprint = {0802.1529},
 primaryClass = {astro-ph},
       adsurl = {https://ui.adsabs.harvard.edu/abs/2008ApJ...686..181F}
}

@BOOK{Ginzburg1964,
       author = {{Ginzburg}, V.~L. and {Syrovatskii}, S.~I.},
        title = "{The Origin of Cosmic Rays}",
         year = 1964,
       adsurl = {https://ui.adsabs.harvard.edu/abs/1964ocr..book.....G}
}

@ARTICLE{Pepe2015,
       author = {{Pepe}, Carolina and {Vila}, Gabriela S. and {Romero}, Gustavo E.},
        title = "{Lepto-hadronic model for the broadband emission of Cygnus X-1}",
      journal = {\aap},
         year = 2015,
        month = dec,
       volume = {584},
          eid = {A95},
        pages = {A95},
          doi = {10.1051/0004-6361/201527156},
archivePrefix = {arXiv},
       eprint = {1509.08514},
 primaryClass = {astro-ph.HE},
       adsurl = {https://ui.adsabs.harvard.edu/abs/2015A&A...584A..95P}
}

@ARTICLE{Kantzas2021,
       author = {{Kantzas}, D. and {Markoff}, S. and {Beuchert}, T. and {Lucchini}, M. and {Chhotray}, A. and {Ceccobello}, C. and {Tetarenko}, A.~J. and {Miller-Jones}, J.~C.~A. and {Bremer}, M. and {Garcia}, J.~A. and {Grinberg}, V. and {Uttley}, P. and {Wilms}, J.},
        title = "{A new lepto-hadronic model applied to the first simultaneous multiwavelength data set for Cygnus X-1}",
      journal = {\mnras},
         year = 2021,
        month = jan,
       volume = {500},
       number = {2},
        pages = {2112-2126},
          doi = {10.1093/mnras/staa3349},
archivePrefix = {arXiv},
       eprint = {2010.08501},
 primaryClass = {astro-ph.HE},
       adsurl = {https://ui.adsabs.harvard.edu/abs/2021MNRAS.500.2112K}
}

@ARTICLE{mattox1996,
       author = {{Mattox}, J.~R. and {Bertsch}, D.~L. and {Chiang}, J. and {Dingus}, B.~L. and {Digel}, S.~W. and {Esposito}, J.~A. and {Fierro}, J.~M. and {Hartman}, R.~C. and {Hunter}, S.~D. and {Kanbach}, G. and {Kniffen}, D.~A. and {Lin}, Y.~C. and {Macomb}, D.~J. and {Mayer-Hasselwander}, H.~A. and {Michelson}, P.~F. and {von Montigny}, C. and {Mukherjee}, R. and {Nolan}, P.~L. and {Ramanamurthy}, P.~V. and {Schneid}, E. and {Sreekumar}, P. and {Thompson}, D.~J. and {Willis}, T.~D.},
        title = "{The Likelihood Analysis of EGRET Data}",
      journal = {\apj},
         year = 1996,
        month = apr,
       volume = {461},
        pages = {396},
          doi = {10.1086/177068},
       adsurl = {https://ui.adsabs.harvard.edu/abs/1996ApJ...461..396M}
}

@ARTICLE{ballet2026,
       author = {{Ballet}, J. and {Bruel}, P. and {Burnett}, T.~H. and {Lott}, B.},
        title = "{Fermi-LAT 16-year Source List}",
      journal = {arXiv e-prints},
         year = 2026,
        month = feb,
          eid = {arXiv:2602.22148},
        pages = {arXiv:2602.22148},
          doi = {10.48550/arXiv.2602.22148},
archivePrefix = {arXiv},
       eprint = {2602.22148},
 primaryClass = {astro-ph.HE},
       adsurl = {https://ui.adsabs.harvard.edu/abs/2026arXiv260222148B}
}

@ARTICLE{malkov2001,
       author = {{Malkov}, M.~A. and {Drury}, L. O'C.},
        title = "{Nonlinear theory of diffusive acceleration of particles by shock waves}",
      journal = {Reports on Progress in Physics},
         year = 2001,
        month = apr,
       volume = {64},
       number = {4},
        pages = {429-481},
          doi = {10.1088/0034-4885/64/4/201},
       adsurl = {https://ui.adsabs.harvard.edu/abs/2001RPPh...64..429M}
}

@INCOLLECTION{biermann2001,
       author = {{Biermann}, Peter L. and {Sigl}, Guenter},
        title = "{Introduction to Cosmic Rays}",
    booktitle = {Physics and Astrophysics of Ultra-High-Energy Cosmic Rays},
         year = 2001,
       editor = {{Lemoine}, M. and {Sigl}, G.},
       volume = {576},
        pages = {1},
          doi = {10.48550/arXiv.astro-ph/0202425},
       adsurl = {https://ui.adsabs.harvard.edu/abs/2001LNP...576....1B}
}

@ARTICLE{masunaga2000,
       author = {{Masunaga}, Hirohiko and {Inutsuka}, Shu-ichiro},
        title = "{A Radiation Hydrodynamic Model for Protostellar Collapse. II. The Second Collapse and the Birth of a Protostar}",
      journal = {\apj},
         year = 2000,
        month = mar,
       volume = {531},
       number = {1},
        pages = {350-365},
          doi = {10.1086/308439},
       adsurl = {https://ui.adsabs.harvard.edu/abs/2000ApJ...531..350M}
}

@ARTICLE{aarnio2012,
       author = {{Aarnio}, A. and {Llama}, J. and {Jardine}, M. and {Gregory}, S.~G.},
        title = "{Mechanical equilibrium of hot, large-scale magnetic loops on T Tauri stars}",
      journal = {\mnras},
         year = 2012,
        month = apr,
       volume = {421},
       number = {2},
        pages = {1797-1802},
          doi = {10.1111/j.1365-2966.2012.20434.x},
archivePrefix = {arXiv},
       eprint = {1112.5356},
 primaryClass = {astro-ph.SR},
       adsurl = {https://scixplorer.org/abs/2012MNRAS.421.1797A}
}

@INPROCEEDINGS{flaccomio2009b,
       author = {{Flaccomio}, E. and {Stelzer}, B. and {Sciortino}, S. and {Pillitteri}, I. and {Micela}, G.},
        title = "{The disk/activity connection results from DROXO}",
    booktitle = {15th Cambridge Workshop on Cool Stars, Stellar Systems, and the Sun},
         year = 2009,
       editor = {{Stempels}, Eric},
       series = {American Institute of Physics Conference Series},
       volume = {1094},
        month = feb,
    publisher = {AIP},
        pages = {317-320},
          doi = {10.1063/1.3099109},
       adsurl = {https://scixplorer.org/abs/2009AIPC.1094..317F}
}








\bsp	
\label{lastpage}
\end{document}